\documentclass[aps,prl,twocolumn,superscriptaddress,longbibliography,nofootinbib,floatfix,preprintnumbers]{revtex4-2}
\pdfoutput=1
\usepackage{amsmath,amssymb,bm}
\usepackage{array}
\usepackage{upgreek}
\usepackage{graphicx}
\usepackage{placeins}
\usepackage[dvipsnames]{xcolor}
\usepackage[colorlinks=true,linkcolor=RoyalBlue,citecolor=RoyalBlue,urlcolor=RoyalBlue,unicode=true]{hyperref}
\hypersetup{pdftitle={Switching the Mpemba Effect by Circulation Reversal},pdfauthor={Mira\c{c} Kerem Maden, \"Ozg\"ur E. M\"ustecapl{\i}o\u{g}lu, Mauro Paternostro}}

\newcommand{\e}{\mathrm{e}}
\newcommand{\dd}{\mathrm{d}}
\newcommand{\kB}{k_{\mathrm{B}}}
\newcommand{\Tb}{T_b}

\newcommand{\ipp}[2]{\langle #1,#2\rangle_\pi}

\newcommand{\nrm}[1]{\lVert #1\rVert_\pi}
\newcommand{\Lk}{L_\kappa}
\newcommand{\Lmk}{L_{-\kappa}}

\begin{document}

\preprint{Working paper}
\title{Switching the Mpemba Effect by Circulation Reversal}

\author{Mira\c{c} Kerem Maden}
\email[Contact author: ]{mmaden25@ku.edu.tr}
\affiliation{Department of Physics, Ko\c{c} University, 34450 Sar{\i}yer, Istanbul, T\"urkiye}
\author{\"Ozg\"ur E. M\"ustecapl{\i}o\u{g}lu}
\affiliation{Department of Physics, Ko\c{c} University, 34450 Sar{\i}yer, Istanbul, T\"urkiye}
\affiliation{T\"UB\.{I}TAK Research Institute for Fundamental Sciences (TBAE), 41470 Gebze, T\"urkiye}
\author{Mauro Paternostro}
\affiliation{Universit\`a degli Studi di Palermo, Dipartimento di Fisica e Chimica -- Emilio Segr\`e, via Archirafi 36, I-90123 Palermo, Italy}
\affiliation{Centre for Quantum Materials and Technologies, School of Mathematics and Physics, Queen's University Belfast, BT7 1NN, United Kingdom}
\date{December 30, 2026}

\begin{abstract}
In the Mpemba effect, a hotter system ends closer to the steady state than a colder one. Earlier work controlled the effect by changing the steady state, the relaxation rates, or the initial states. We show that the effect can be controlled with all three fixed. A transverse force makes a Brownian particle circulate along the lines of constant energy of a landscape with several wells. Reversing the circulation changes none of the three but exchanges the left and right eigenfunctions of the slowest relaxation mode. In a selected example, the reversal makes the effect appear or disappear.
\end{abstract}

\maketitle

The Mpemba effect is named after the observation that hot water can freeze before cold water~\cite{Mpemba1969}.
Lu and Raz formulated the effect for a system that relaxes in contact with a heat bath toward thermal equilibrium at the bath temperature, which is the steady state~\cite{LuRaz2017}.
The system starts in thermal equilibrium at a hot temperature or at a colder temperature, both above the bath temperature.
We call the two initial states the hot start and the cold start.
The Mpemba effect occurs when the hot start begins farther from the steady state than the cold start and ends closer.
The deviation of the probability distribution of the system from the steady state is a sum of relaxation modes.
Each relaxation mode decays exponentially with its own rate.
Late in the relaxation, only the slowest mode remains, i.e., the mode with the smallest rate.
The amplitude of the slowest mode is the coefficient of the slowest mode in the sum of modes.
The amplitude depends on the start.
At late times, the start with the smaller magnitude of the amplitude is closer to the steady state~\cite{LuRaz2017,Teza2026}.
The strong Mpemba effect is the exponentially faster relaxation of a start whose slowest-mode amplitude is zero~\cite{Klich2019}.

Experiments with colloidal particles, trapped ions, and quantum simulators have observed the strong Mpemba effect~\cite{Kumar2020,Zhang2025}, the inverse Mpemba effect, in which both starts are colder than the bath and the colder start ends closer~\cite{Kumar2022,Shapira2024}, and the quantum Mpemba effect~\cite{Joshi2024}.
Reference~\cite{Ares2025} reviews the quantum Mpemba effects.
Earlier work has controlled whether the effect occurs by shaping the potential energy landscape of the system~\cite{Kumar2020,Walker2021,Liu2026}, by changing the dynamics, for example the transition rates~\cite{Biswas2025,Teza2023,Bera2026,Gelbwaser2026}, or by selecting the initial states~\cite{Klich2019,Carollo2021,Zhang2025}.
Each of the three ways changes the steady state, the relaxation rates, or the initial states.
We ask whether the Mpemba effect can appear or disappear while the steady state, every relaxation rate, the hot start, and the cold start stay fixed.

\begin{figure*}[t]
\includegraphics[width=\textwidth]{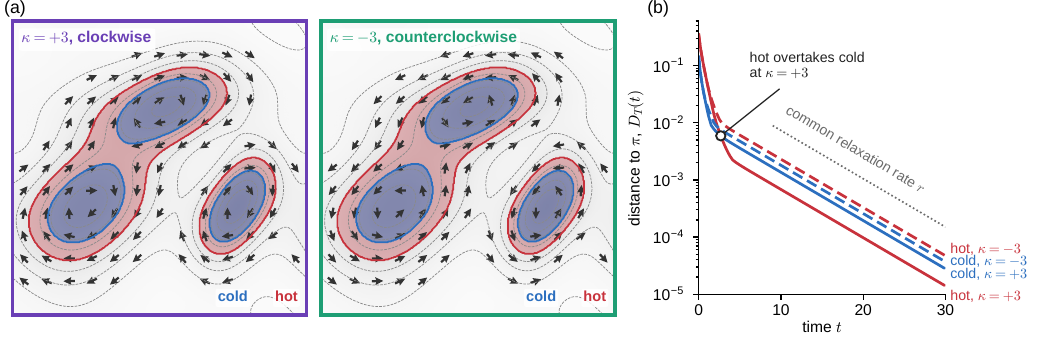}
\caption{Reversing the circulation changes the outcome, while the steady state and the late-time rate stay the same.
We selected the landscape and the pair of temperatures to show opposite outcomes.
(a)~Two copies of the unit cell of the periodic landscape.
Gray shading shows $U$, darker for lower $U$, and dashed lines are lines of constant energy.
Arrows show only the direction of the circulation, which is clockwise around each well at $\kappa=+3$ (left) and counterclockwise at $\kappa=-3$ (right).
The red region is the smallest region that contains half of the probability of the hot start, $T_h=2.57\,\Tb$.
The blue region is the corresponding region of the cold start, $T_c=1.37\,\Tb$.
The regions are identical in both copies, because a thermal start does not depend on $\kappa$.
(b)~Total-variation distance $D_T(t)$ to the steady state $\pi$, on a logarithmic axis, against time $t$, for the hot start (red) and the cold start (blue), at $\kappa=+3$ (solid) and at $\kappa=-3$ (dashed).
The curves are numerical solutions of the equation for the probability density on a periodic grid of $160^2$ square cells (SM, Sec.~S7).
At late times the four curves are parallel to the dotted line, which decays as $\e^{-rt}$ with the rate $r=0.194$ common to both directions.
At $\kappa=+3$ the hot curve crosses below the cold curve at $t=2.69$ (circle) and stays below.
At $\kappa=-3$ the hot curve stays above the cold curve.
The unit cell measures $2\pi d\times2\pi d$, the bath temperature is $\kB\Tb=0.806\,E_0$, and time is in units of $d^2/(\mu E_0)$.}
\label{fig1}
\end{figure*}

We consider an overdamped Brownian particle in a two-dimensional energy landscape with several wells, in contact with a heat bath.
In addition to the force of the landscape, which points toward lower energy, a second force acts on the particle.
The second force is perpendicular to the first force and moves the particle along the lines of constant energy.
We call the motion that the second force produces the circulation.
We prove that reversing the direction of the circulation changes neither the steady state, which is the Boltzmann distribution of the landscape at the bath temperature, nor any relaxation rate.
The hot start and the cold start are Boltzmann distributions of the landscape at the hot and the cold temperature and do not depend on the circulation.
For a landscape and a pair of temperatures that we selected, the numerical solution of the relaxation shows the Mpemba effect for one direction of the circulation and not for the other direction (Fig.~\ref{fig1}).

Deg\"unther and Seifert considered a particle on a ring in an asymmetric periodic potential~\cite{Degunther2022}.
The particle is first held in the steady state under a constant force along the ring and then relaxes after the force is removed.
The strong Mpemba effect occurs for one sign of the force only.
The two signs of the force prepare two different initial states, and both initial states relax under the same dynamics.
Yan \textit{et al.} considered a quantum system coupled to two reservoirs~\cite{Yan2026}.
Interchanging the parameters of the two reservoirs makes the strong Mpemba effect appear or disappear for a fixed pair of initial states.
The interchange leaves all relaxation rates unchanged and changes the steady state.
In the present work, the same start relaxes under two dynamics that differ only in the direction of the circulation.
The two dynamics share the steady state and all relaxation rates.

\textit{Model}---The position $\bm{x}$ of the particle in the plane obeys
\begin{equation}
\dd\bm{x}=-\mu\,(I+\kappa J)\,\nabla U(\bm{x})\,\dd t+\sqrt{2\mu\kB\Tb}\,\dd\bm{W}_t .
\label{eq:motion}
\end{equation}
Here $U$ is the energy landscape, $\mu$ is the mobility, $\kB$ is the Boltzmann constant, $\Tb$ is the bath temperature, $t$ is the time, and $\bm{W}_t$ is a two-dimensional Wiener process, which describes the thermal noise.
The matrix $I$ is the identity, and the matrix $J$ rotates a vector by $90^\circ$ counterclockwise.
The drift $-\mu\nabla U$ is the motion toward lower energy that the force of the landscape produces.
The drift $-\mu\kappa J\nabla U$, with a real number $\kappa$, is the circulation, the motion that the second force produces.
The circulation is perpendicular to $\nabla U$ at every point.
The circulation therefore does not change the energy of the particle and is directed along the line of constant energy through $\bm{x}$.
The speed of the circulation is $|\kappa|$ times the speed of the motion toward lower energy at the same point.
For $\kappa>0$ the circulation runs clockwise around every minimum of $U$, and for $\kappa<0$ counterclockwise.
We call the sign of $\kappa$ the direction of the circulation and $|\kappa|$ the strength of the circulation.
Reversing the circulation means replacing $\kappa$ by $-\kappa$ at fixed $U$, $\mu$, and $\Tb$.
The two directions are $+\kappa$ and $-\kappa$ at the same strength.
We measure lengths in units of a length $d$ of the landscape, energies in units of an energy $E_0$ of the landscape, and times in units of $d^2/(\mu E_0)$.

For both directions the steady state is the Boltzmann distribution of the landscape at the bath temperature, $\pi(\bm{x})\propto\exp[-U(\bm{x})/\kB\Tb]$.
Without the circulation, the motion toward lower energy and the thermal noise balance at $\pi$, and the net flow of probability vanishes at every point.
The circulation adds a flow of probability along the lines of constant energy.
The added flow has no sources and no sinks, so the added flow leaves $\pi$ unchanged for both signs of $\kappa$.

A thermal start is the Boltzmann distribution of the landscape at a temperature $T\neq\Tb$, $p_T(\bm{x})\propto\exp[-U(\bm{x})/\kB T]$.
A thermal start does not depend on $\kappa$.
The hot start has the temperature $T_h$ and the cold start has the temperature $T_c$, with $T_h>T_c>\Tb$.
We write $p_T(\bm{x},t)$ for the probability density of the particle at time $t$, for a particle that starts from $p_T$ at $t=0$ and moves according to Eq.~\eqref{eq:motion}.
We measure the distance of $p_T(\bm{x},t)$ from the steady state by the total-variation distance,
\begin{equation}
D_T(t)=\frac{1}{2}\int\bigl|p_T(\bm{x},t)-\pi(\bm{x})\bigr|\,\dd\bm{x} .
\label{eq:tv}
\end{equation}
At $t=0$ the hot start is farther from $\pi$ than the cold start in the total-variation distance, and at least as far in every distance that no Markov chain with the steady state $\pi$ increases [Supplemental Material (SM)~\cite{SM}, Sec.~S1].
For one direction, the Mpemba effect occurs when $D_{T_h}(t)<D_{T_c}(t)$ at all times after some time.
For a pair of temperatures $(T_h,T_c)$ and one direction, the outcome is yes if the Mpemba effect occurs and no if the Mpemba effect does not occur.
The two directions have opposite outcomes when the Mpemba effect occurs for exactly one direction.

\textit{Slowest mode}---We assume that the slowest mode of Eq.~\eqref{eq:motion} decays at a real rate $r$, without oscillation.
We checked the assumption at every parameter value at which we use an amplitude (SM, Sec.~S7).
At late times the deviation of the probability density from $\pi$ then has a fixed shape and decays as $\e^{-rt}$,
\begin{equation}
p_T(\bm{x},t)-\pi(\bm{x})\simeq a(\kappa;T)\,\e^{-rt}\,\pi(\bm{x})\,\rho_\kappa(\bm{x}) .
\label{eq:late}
\end{equation}
The coefficient $a(\kappa;T)$ is the amplitude of the slowest mode in the thermal start,
\begin{equation}
a(\kappa;T)=\int p_T(\bm{x})\,\ell_\kappa(\bm{x})\,\dd\bm{x} .
\label{eq:amp}
\end{equation}
The functions $\ell_\kappa$ and $\rho_\kappa$ are the slowest left and right eigenfunctions at the circulation $\kappa$ (Appendix~A).
The product $\pi\rho_\kappa$ is the shape of the deviation from $\pi$ that remains at late times.
The value $\ell_\kappa(\bm{x})$ is the contribution of a particle released at $\bm{x}$ to the amplitude.
Equation~\eqref{eq:amp} states that the amplitude is the average of $\ell_\kappa$ over the thermal start.
Equation~\eqref{eq:late}, with the amplitude of Eq.~\eqref{eq:amp}, does not change if $\ell_\kappa$ is multiplied by a constant and $\rho_\kappa$ is divided by the same constant.
Appendix~A fixes the constant.
No outcome depends on the constant, because every outcome compares two amplitudes at one direction.
Inserting Eq.~\eqref{eq:late} into Eq.~\eqref{eq:tv} gives $D_T(t)\propto|a(\kappa;T)|\,\e^{-rt}$ at late times, with the same constant of proportionality for all thermal starts at one direction.
At the direction $\kappa$, the Mpemba effect therefore occurs if $|a(\kappa;T_h)|<|a(\kappa;T_c)|$ and does not occur if $|a(\kappa;T_h)|>|a(\kappa;T_c)|$.
The criterion is known without circulation~\cite{LuRaz2017,Teza2026}.

\textit{Reversal of the circulation}---A recording of the particle in the steady state at $+\kappa$, read backward in time, has the statistics of a recording in the steady state at $-\kappa$~\cite{Lelievre2013}.
Two results follow (Appendix~A).
First, every relaxation rate is the same for both directions, including the rate $r$.
Second, with the normalization of Appendix~A, the reversal exchanges the slowest left and right eigenfunctions,
\begin{equation}
\ell_\kappa=\rho_{-\kappa},\qquad \rho_\kappa=\ell_{-\kappa} .
\label{eq:swap}
\end{equation}
In Eqs.~\eqref{eq:late} and \eqref{eq:amp}, $\ell_\kappa$ is evaluated at the point where the particle starts, and $\rho_\kappa$ at the point where the particle is found at a later time.
Reading the recording backward exchanges the two points.

A thermal start is the same for both directions.
By Eqs.~\eqref{eq:amp} and \eqref{eq:swap}, the amplitude of a thermal start is the average of $\ell_\kappa$ over the start at $+\kappa$, and the average of $\rho_\kappa$ over the start at $-\kappa$.
The two amplitudes of one thermal start can differ only if $\ell_\kappa\neq\rho_\kappa$.
The generator of Eq.~\eqref{eq:motion}, $\Lk=L_0+\kappa G$, gives the rate of change of the average of a function of the position (Appendix~A).
Here $L_0$ generates the relaxation without circulation, and $\kappa G$ generates the circulation.
If $L_0$ and $G$ commute, then $\ell_\kappa=\rho_\kappa$ (SM, Sec.~S1).
A difference between $\ell_\kappa$ and $\rho_\kappa$ makes different amplitudes possible and does not by itself decide an outcome.

We selected the example of Fig.~\ref{fig1} because the example has opposite outcomes.
The landscape is periodic and has three wells (SM, Sec.~S7).
The starts have $T_h=2.57\,\Tb$ and $T_c=1.37\,\Tb$, and the circulation has the strength $|\kappa|=3$.
At late times all four distance curves of Fig.~\ref{fig1}(b) decay with the same rate, $r=0.194$.
At $\kappa=+3$ the computed amplitudes give $|a(\kappa;T_h)/a(\kappa;T_c)|=0.50$, and the hot start ends closer to $\pi$ than the cold start.
At $\kappa=-3$ the ratio is $1.28$, and the hot start ends farther from $\pi$ than the cold start.

The circulation moves probability along the lines of constant energy, in opposite senses for the two directions.
The energy of the particle changes through the motion toward lower energy and through the thermal noise, at a mean rate that depends on the steepness and on the curvature of the landscape at the position of the particle.
The two directions move the probability to different points of the same line of constant energy.
The amplitudes of the two directions can therefore differ only if the steepness or the curvature varies between points of equal energy, and only if the slowest mode without circulation also varies between points of equal energy (SM, Sec.~S2).

\begin{figure}[t]
\includegraphics[width=\columnwidth]{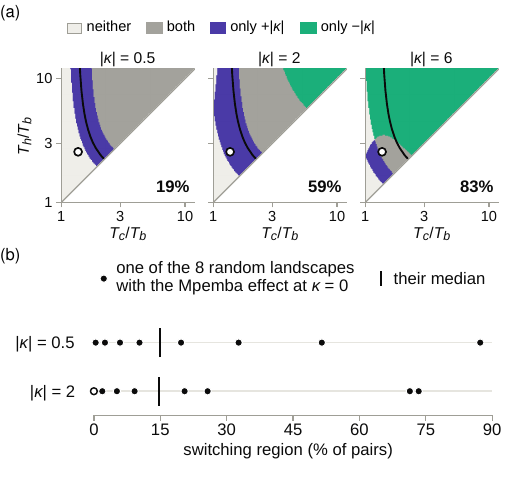}
\caption{On the selected landscape a large fraction of the pairs of thermal starts has opposite outcomes, and among random landscapes opposite outcomes occur mainly on landscapes that show the Mpemba effect without circulation.
All values are computed on grids of square cells (SM, Sec.~S7).
A pair $(T_h,T_c)$ shows the Mpemba effect at one direction if $|a(\kappa;T_h)|<|a(\kappa;T_c)|$.
(a)~Landscape of Fig.~\ref{fig1}, on a grid of $320^2$ cells, for the 24\,090 pairs $T_c<T_h$ of 220 temperatures log-spaced between $1.005\,\Tb$ and $30\,\Tb$.
Each map shows the pairs up to $12\,\Tb$ at one strength $|\kappa|$.
The Mpemba effect occurs at neither direction (light gray), at both directions (gray), only at $+|\kappa|$ (violet), or only at $-|\kappa|$ (green).
The violet and green pairs form the switching region, and the percentage in each map is the fraction of all 24\,090 pairs in the switching region, including the pairs above $12\,\Tb$ that the map does not show.
The black line is the boundary between pairs with and without the Mpemba effect at $\kappa=0$.
The circle marks the pair of Fig.~\ref{fig1}.
(b)~Size of the switching region for the 8 of 48 random landscapes that show the Mpemba effect at $\kappa=0$, on grids of $96^2$ cells, for the 7140 pairs of 120 temperatures in the same range.
Each dot is one landscape.
The open dot marks a landscape with an empty switching region at $|\kappa|=2$.
Each vertical bar marks the median of the 8 landscapes.
The 40 landscapes without the Mpemba effect at $\kappa=0$ are not shown, and one of the 40 has a switching region.}
\label{fig2}
\end{figure}

\textit{Mirror symmetry}---A landscape has a mirror line if the reflection across the line leaves $U$ unchanged.
A landscape has a glide line if the reflection across the line, followed by a translation along the line, leaves $U$ unchanged.
A reflection turns clockwise motion into counterclockwise motion.
The mirror image of a trajectory at $+\kappa$ is therefore a trajectory at $-\kappa$ (SM, Sec.~S3).
A thermal start and the steady state are unchanged by the reflection, because both depend on the position only through $U$.
On a landscape with a mirror line or a glide line, the two directions therefore give the same distance $D_T(t)$ at every time and for every thermal start.
Every pair of thermal starts then has the same outcome at both directions.
The proof does not assume that the slowest mode decays at a real rate.
Opposite outcomes therefore require a landscape without a mirror line and without a glide line, such as the landscape of Fig.~\ref{fig1}.

\textit{How often the outcomes differ}---On a grid of temperatures, the switching region is the set of pairs $(T_h,T_c)$ with opposite outcomes.
The size of the switching region is the fraction of all pairs of the grid that the switching region contains.
On the selected landscape, the switching region contains $19\%$ of the pairs at $|\kappa|=0.5$ and $83\%$ at $|\kappa|=6$ [Fig.~\ref{fig2}(a)].
The selected landscape is not typical (SM, Table~S2).
We drew random landscapes with three or four wells and kept 48 of 54 after a screen (SM, Sec.~S7).
For every kept landscape we classified all pairs of 120 temperatures at $|\kappa|=0.5$ and at $|\kappa|=2$.
Without circulation, 8 of the 48 landscapes show the Mpemba effect for some pairs, and 40 landscapes show the Mpemba effect for no pair.
All 8 landscapes with the effect have a switching region at $|\kappa|=0.5$ [Fig.~\ref{fig2}(b)].
Only one of the 40 landscapes without the effect has a switching region (SM, Table~S2).
For weak circulation, a first-order expansion shows that the pairs with opposite outcomes lie in a band around the boundary between pairs with and without the Mpemba effect at $\kappa=0$, and that the width of the band is proportional to $|\kappa|$ (SM, Sec.~S4).
A landscape without the effect at $\kappa=0$ has no boundary in the computed temperature range and therefore no band.
The band surrounds the black line in Fig.~\ref{fig2}(a) at $|\kappa|=0.5$.

\textit{Measurement}---A thermal start is the steady state raised to a power, $p_T\propto\pi^{\Tb/T}$.
We divide a recording of the particle in the steady state at $+\kappa$ into segments of duration $t$.
We give each segment a weight proportional to $\pi^{\Tb/T-1}$, evaluated at the first point of the segment.
The weighted average of a bounded function of the position over the last points of the segments then approaches, for a long recording, the average of the function at time $t$ in the relaxation from $p_T$ at $+\kappa$~\cite{Prinz2011,Wu2017,Klus2018}.
If the weight is evaluated at the last point and the function at the first point, the weighted average approaches, for a long recording, the average at time $t$ in the relaxation from $p_T$ at $-\kappa$, because the recording read backward is a recording at $-\kappa$~\cite{Lelievre2013,DaCosta2023}.
On a periodic landscape, one recording at one direction therefore gives the relaxation from every thermal start at both directions, and no thermal start has to be prepared (SM, Sec.~S6).
A test of whether an experiment produces the dynamics at $-\kappa$ still requires a physical reversal of the circulation.

One physical source of the circulation is the gyrotropic force on a magnetic skyrmion, which is a localized texture of the magnetization of a thin film that moves as a rigid particle.
The gyrotropic force is perpendicular to the velocity of the skyrmion.
The standard equation of motion of a skyrmion in the potential of the film reduces to Eq.~\eqref{eq:motion} (Appendix~B)~\cite{Thiele1973,Schutte2014}.
Reversing the applied magnetic field reverses the sign of $\kappa$~\cite{Zhao2020} and leaves $U$ and $\mu$ unchanged under the conditions of Appendix~B.
For a skyrmion driven by a force, $|\kappa|$ is the tangent of the angle between the velocity and the force, which is called the skyrmion Hall angle.
In the cited films, measured skyrmion Hall angles lie between about $9^\circ$ and about $50^\circ$~\cite{Zeissler2020,Jiang2017,Litzius2017,Juge2019}, which corresponds to $|\kappa|$ between about $0.16$ and about $1.2$.
The measured values are for skyrmions driven by a current.
The value of $\kappa$ for thermal motion may differ, because simulations of driven skyrmions in a disordered film show a Hall angle that grows with the drive~\cite{Reichhardt2016}.
On the selected landscape, $19\%$ of the pairs have opposite outcomes at $|\kappa|=0.5$, which lies inside the measured range.

\textit{Scope}---The equal rates, Eq.~\eqref{eq:swap}, and the reweighting of a recording use only Eq.~\eqref{eq:A1} of Appendix~A.
The three results therefore hold for every dynamics that obeys Eq.~\eqref{eq:A1}, for example for odd-diffusive particles, which are particles that move partly perpendicular to an applied force~\cite{Kalz2022,Kalz2024}, and for random jumps between discrete states (SM, Sec.~S1).
The condition that the steepness or the curvature, and the slowest mode without circulation, vary between points of equal energy also requires a circulation that moves probability only along the lines of constant energy.
The proofs also hold for starts colder than the bath, which is the setting of the inverse Mpemba effect (SM, Sec.~S8).

\textit{Conclusion}---For a selected landscape and pair of temperatures, reversing the circulation makes the Mpemba effect appear or disappear while the steady state, every relaxation rate, and both thermal starts stay fixed.
The steady state and the relaxation rates therefore do not determine whether the Mpemba effect occurs.
We proved that the reversal keeps the steady state and the rates and exchanges the functions $\ell_\kappa$ and $\rho_\kappa$.
We also computed opposite outcomes for 9 of 48 random landscapes at $|\kappa|=0.5$.
We proved that opposite outcomes of thermal starts are impossible on a landscape with a mirror line or a glide line.
The tests with a steady-state recording and with skyrmions are proposals.

\begin{acknowledgments}
\textit{Acknowledgments}---While preparing this manuscript, the authors used Anthropic's Claude Opus 5.5 for language refinement, code, and assistance with some proofs. The authors directed this use and checked every proof, calculation, and numerical result; all scientific content and interpretation are the responsibility of the authors.
\end{acknowledgments}

\textit{Data availability}---The code that generates all numbers and figures of this Letter and its Supplemental Material, and the stored results, will be made openly available on Zenodo upon journal publication.

\nocite{Onsager1931,Casimir1945,Kaiser2017,ReyBellet2015,Ghimenti2023,Longhi2025,BenAbdallah2026,VanVu2025,Abdoli2026,Kato1995,Gruber2022,Dohi2023,Zazvorka2019,Cohen2005,Jun2012,Jun2014,Scharfetter1969,Fan1950}
\bibliography{refs}

\section*{End Matter}
\newcommand{\appendixeq}[1]{\setcounter{equation}{0}\renewcommand{\theequation}{#1\arabic{equation}}\ifdefined\theHequation\renewcommand{\theHequation}{#1\arabic{equation}}\fi}

\appendixeq{A}
\textit{Appendix A: Generator, time reversal, and normalization}---The generator $\Lk$ of Eq.~\eqref{eq:motion} is the operator that gives the rate of change of an average.
For a function $f$ of the position, the average of $f$ changes at a rate equal to the average of $\Lk f$.
The generator is the sum $\Lk=L_0+\kappa G$, with $L_0f=\mu(\kB\Tb\Delta f-\nabla U\cdot\nabla f)$ and $Gf=-\mu(J\nabla U)\cdot\nabla f$, where $\Delta$ is the Laplacian.
The operator $L_0$ generates the relaxation without circulation, and the operator $\kappa G$ generates the circulation.
We write $\ipp{f}{g}=\int f g\,\pi\,\dd\bm{x}$ for the average of the product of two functions $f$ and $g$ in the steady state.
The adjoint $L^\dagger$ of an operator $L$ is the operator that obeys $\ipp{f}{Lg}=\ipp{L^\dagger f}{g}$ for all functions $f$ and $g$.
Integration by parts gives $L_0^\dagger=L_0$, and the absence of sources and sinks of the circulating flow gives $G^\dagger=-G$~\cite{Hwang2005,Lelievre2013,Duncan2016}.
In the steady state at the circulation $\kappa$, we write $C^\kappa_{fg}(t)$ for the average of the product of $f$ at one time and $g$ at a time $t$ later.
The two properties of $L_0$ and $G$ give
\begin{equation}
\Lk^\dagger=\Lmk,\qquad C^\kappa_{fg}(t)=C^{-\kappa}_{gf}(t) .
\label{eq:A1}
\end{equation}
The first relation states that the adjoint of the generator is the generator of the reversed circulation.
The second relation follows from the first relation, because $C^\kappa_{fg}(t)=\ipp{f}{\e^{t\Lk}g}$.
The second relation is the two-time form of the statement that a steady-state recording at $+\kappa$, read backward in time, has the statistics of a recording at $-\kappa$~\cite{Lelievre2013}.

An operator and the adjoint of the operator have the same eigenvalues, up to complex conjugation.
The generator $\Lk$ is real, so every complex eigenvalue of $\Lk$ has a complex-conjugate partner.
By Eq.~\eqref{eq:A1}, the generators $\Lk$ and $\Lmk$ therefore have the same eigenvalues.
The relaxation rates are the negatives of the real parts of the eigenvalues.
Every relaxation rate is therefore the same for both directions.
We write a probability density as $p=\pi(1+q)$.
The function $q$ evolves as $\partial_t q=\Lk^\dagger q$, and $\Lk^\dagger=\Lmk$ by Eq.~\eqref{eq:A1}.
The slowest left eigenfunction $\ell_\kappa$ and the slowest right eigenfunction $\rho_\kappa$ are defined by $\Lk\ell_\kappa=-r\ell_\kappa$ and $\Lmk\rho_\kappa=-r\rho_\kappa$.
The evolution equation of $q$ is therefore solved by $q=\rho_\kappa\e^{-rt}$, so the deviation $\pi q$ of the density from $\pi$ has the form of Eq.~\eqref{eq:late}.
By the two definitions, the functions $\ell_\kappa$ and $\rho_{-\kappa}$ obey the same equation, $\Lk f=-rf$.
By the assumption on the slowest mode, all solutions of the equation $\Lk f=-rf$ are multiples of one function (SM, Sec.~S1).
The function $\ell_\kappa$ is therefore a constant times $\rho_{-\kappa}$.
The normalization of the next paragraph makes the constant equal to 1, and the result is Eq.~\eqref{eq:swap}.

Equation~\eqref{eq:late} holds with the condition $\ipp{\rho_\kappa}{\ell_\kappa}=1$.
The condition does not change if $\ell_\kappa$ is multiplied by a constant and $\rho_\kappa$ is divided by the same constant.
We fix the magnitude of the constant by the condition $\nrm{\ell_\kappa}=\nrm{\rho_\kappa}$, where $\nrm{f}=\ipp{f}{f}^{1/2}$ is the root-mean-square value of $f$ in the steady state.
We fix the sign of the constant by continuity in $\kappa$, starting from $\kappa=0$.
At $\kappa=0$ the two eigenfunctions are equal, $\ell_0=\rho_0$, and we take $\ell_0$ positive at the lowest minimum of $U$.
The continuation requires the assumption on the slowest mode at every circulation between $0$ and $\kappa$.

\appendixeq{B}
\textit{Appendix B: Skyrmion realization}---Reference~\cite{Nagaosa2013} reviews the dynamics of magnetic skyrmions.
The velocity $\bm{v}$ of a rigid skyrmion obeys the Thiele equation~\cite{Thiele1973,Schutte2014},
\begin{equation}
\gamma\bm{v}-\mathcal{G}J\bm{v}=-\nabla V+\bm{\zeta} .
\label{eq:B1}
\end{equation}
Here $\gamma$ is the dissipative coefficient, $\mathcal{G}$ is the gyrotropic coefficient, $V$ is the pinning potential, and $\bm{\zeta}$ is the thermal force.
The pinning potential is the potential energy of the skyrmion as a function of the position of the skyrmion in the film.
The term with $\mathcal{G}$ is the gyrotropic force.
At low frequencies the thermal force is white noise with the strength $2\gamma\kB\Tb$~\cite{Schutte2014}.
Solving Eq.~\eqref{eq:B1} for $\bm{v}$ gives Eq.~\eqref{eq:motion} with $U=V$, $\kappa=\mathcal{G}/\gamma$, and $\mu=1/[\gamma(1+\kappa^2)]$.
The mobility $\mu$ depends on $\kappa$ only through $\kappa^2$, so the reversal of $\kappa$ changes neither $\mu$ nor the unit of time.

We write $\bm{m}$ for the magnetization texture of the skyrmion and $\bm{B}$ for the applied magnetic field.
The magnetic energy of the film does not change if $\bm{m}$ and $\bm{B}$ are reversed together (SM, Sec.~S6).
The texture $-\bm{m}$ in the field $-\bm{B}$ therefore has the same pinning potential $V$ as the texture $\bm{m}$ in the field $\bm{B}$.
The gyrotropic coefficient $\mathcal{G}$ is proportional to the topological charge of the texture, an integral over the texture that changes sign when $\bm{m}$ is reversed.
The dissipative coefficient $\gamma$ does not change when $\bm{m}$ is reversed.
Reversing the field therefore replaces $\mathcal{G}$ by $-\mathcal{G}$ at fixed $V$, $\gamma$, and $\Tb$.
The replacement is the reversal of $\kappa$ at fixed $U$ and $\mu$.
The argument requires four conditions.
First, the film has no exchange bias and no frozen magnetic component, because both add energy terms that are odd in $\bm{m}$ and do not reverse with $\bm{B}$.
Second, the pinning does not change when $\bm{m}$ is reversed.
Third, the texture moves rigidly, with unchanged pinning and damping.
Fourth, the inertial time and the memory time of the skyrmion are short compared with the relaxation times of Eq.~\eqref{eq:motion} (SM, Sec.~S6).

\end{document}


\begin{center}
{\large\textbf{Supplemental Material for\\[2pt] ``Switching the Mpemba Effect by Circulation Reversal''}}\\[6pt]
Mira\c{c} Kerem Maden, \"Ozg\"ur E. M\"ustecapl{\i}o\u{g}lu, and Mauro Paternostro
\end{center}
\bigskip

Equations and figures of the Letter are cited by their numbers in the Letter.

\section{S1.\texorpdfstring{\quad}{ }Setting and slowest mode}\label{sec:setting}

\emph{Units and state spaces.}
We measure lengths in units of the length $d$ of the landscape, energies in units of the energy $E_0$ of the landscape, temperatures in units of $E_0/\kB$, and times in units of $d^2/(\mu E_0)$.
The units give $\mu=\kB=1$, and Eq.~(1) becomes $\dd\x=-(I+\kappa J)\nabla U\,\dd t+\sqrt{2\Tb}\,\dd\bm{W}_t$.
Every number of this Supplemental Material is in the units of this paragraph unless a unit is written.
We use two state spaces.
The first state space is the torus $[-\pi,\pi)^2$, for a periodic landscape with the unit cell $2\pi d\times2\pi d$.
The second state space is a finite set of states, for jump processes and for the grids of the numerical solution (Sec.~S7).

\emph{Generators and Eq.~(A1).}
Appendix~A of the Letter defines the generator $\Lk=L_0+\kappa G$, the average $\ipp{f}{g}$, the adjoint, and the steady-state correlation $C^\kappa_{fg}(t)$.
We also write $\avg{f}=\ipp{1}{f}$ for the average of a function $f$ in the steady state.
Equation~(A1) holds in three settings.
On the torus, Eq.~(A1) holds for the operators defined on the functions with square-integrable second derivatives.
For the jump processes of the next paragraph, Eq.~(A1) holds whenever all rates are non-negative.
On the grids of Sec.~S7, Eq.~(A1) holds exactly.
If the circulation comes from a magnetic field, Eq.~(A1) is the Onsager--Casimir reciprocity of equilibrium fluctuations~\cite{Onsager1931,Casimir1945}.
The reciprocity applies to two quantities that keep the same sign under time reversal.
The correlation of the first quantity now with the second quantity later, in a magnetic field, equals the correlation of the second quantity now with the first quantity later, in the reversed field.

\emph{Jump processes.}
A jump process moves between a finite number of states.
The particle jumps from state $i$ to state $k$ at the rate $k_{ik}$, and the steady state gives state $i$ the probability $\pi_i$.
We write the steady-state flux from $i$ to $k$ as $\pi_ik_{ik}=c_{ik}+\kappa J_{ik}$.
The conductances are symmetric and non-negative, $c_{ik}=c_{ki}\ge0$.
The circulation is antisymmetric, $J_{ik}=-J_{ki}$, and has no sources, $\sum_kJ_{ik}=0$ for every state $i$.
The circulation therefore leaves the steady state unchanged.
All rates are non-negative exactly when $|\kappa|\le\kappa_{\max}=\min_{J_{ik}\neq0}c_{ik}/|J_{ik}|$.
The two parts of the generator are $(L_0f)_i=\sum_k(c_{ik}/\pi_i)(f_k-f_i)$ and $(Gf)_i=\sum_k(J_{ik}/\pi_i)f_k$.
Every proved statement of this Supplemental Material holds for jump processes, with sums in place of integrals.
The same family of rates appears in Ref.~\cite{Kaiser2017}.

\emph{Equilibrium state or nonequilibrium steady state.}
If $\kappa$ changes sign when time is reversed, as a magnetic field does, $\pi$ is an equilibrium state and produces no entropy~\cite{Kalz2024}.
If $\kappa$ keeps the same sign when time is reversed, as an externally programmed force does, $\pi$ is a nonequilibrium steady state.
The nonequilibrium steady state carries the flow of probability $-\kappa\pi J\nabla U$ and produces entropy at the rate $\dot S/\kB=\kappa^2\avg{|\nabla U|^2}/\Tb$~\cite{DaCosta2023}.
The results hold in both cases, because the results are statements about the generator.

\emph{The assumption on the slowest mode.}
An eigenvalue $\lambda$ of $\Lk$ is called simple if, for every $n\ge1$, the solutions of $(\Lk-\lambda)^nf=0$ are multiples of one function.
We assume three properties of the eigenvalues of $\Lk$.
First, zero is a simple eigenvalue.
Second, the eigenvalue with the next largest real part, $-r<0$, is real, simple, and isolated.
Third, every other eigenvalue has a real part smaller than $-r$.
The rate $r$ is then the rate of the relaxation at late times, and the slowest mode does not oscillate.
We checked the assumption at every parameter value that we use (Sec.~S7).
We left out the parameter values at which the two slowest eigenvalues are a complex pair.

\emph{Late-time forms.}
Under the assumption, Eq.~(3) holds with the amplitude $a(\kappa;T)=\int p_T\ell_\kappa\,\dd\x=\ipp{\ell_\kappa}{q_T}$, where $q_T=p_T/\pi-1$.
The two expressions for the amplitude agree, because $\ell_\kappa$ has zero average in the steady state.
The convergence in Eq.~(3) is uniform in $\x$.
The equation $\Lk\ell_\kappa=-r\ell_\kappa$ gives the meaning of $\ell_\kappa$.
For a particle released at $\x$, the average of $\ell_\kappa$ at the position of the particle at time $t$ is $\e^{-rt}\ell_\kappa(\x)$.
Inserting Eq.~(3) into Eq.~(2) gives the total-variation distance at late times,
\begin{equation}
D_T(t)\simeq\frac{1}{2}\,|a(\kappa;T)|\,\e^{-rt}\,\avg{|\rho_\kappa|} .
\label{eq:S-tv}
\end{equation}
The Kullback--Leibler divergence of a density $p$ from $\pi$ is $\int p\ln(p/\pi)\,\dd\x$.
At late times the Kullback--Leibler divergence of $p_T(\x,t)$ from $\pi$ is
\begin{equation}
\int p_T(\x,t)\ln\frac{p_T(\x,t)}{\pi(\x)}\,\dd\x\simeq\frac{1}{2}\,a(\kappa;T)^2\,\e^{-2rt}\,\nrm{\rho_\kappa}^2 .
\label{eq:S-kl}
\end{equation}
At one direction, the thermal start with the smaller $|a(\kappa;T)|$ is therefore closer to $\pi$ at late times, in the total-variation distance and in the Kullback--Leibler divergence.
If the two magnitudes are equal, faster modes decide the order in the total-variation distance.
In the Kullback--Leibler divergence, higher powers of the slowest-mode term can also decide the order.
The criterion is known without circulation~\cite{LuRaz2017,Teza2026}.
With the normalization of Appendix~A, $\nrm{\rho_{-\kappa}}=\nrm{\ell_\kappa}=\nrm{\rho_\kappa}$.
By Eq.~\eqref{eq:S-kl}, the Kullback--Leibler divergences of one thermal start at $+\kappa$ and at $-\kappa$ therefore have the ratio $a(\kappa;T)^2/a(-\kappa;T)^2$ at late times.
The total-variation distances of one thermal start at $+\kappa$ and at $-\kappa$ do not have the ratio $|a(\kappa;T)/a(-\kappa;T)|$ in general, because $\avg{|\rho_\kappa|}$ and $\avg{|\rho_{-\kappa}|}$ are different numbers in general.

\emph{Nonreversible samplers.}
Nonreversible samplers are algorithms that sample a target distribution $\pi$ by simulating a dynamics with the steady state $\pi$ and with an added drift such as the circulation~\cite{Hwang2005,Lelievre2013,ReyBellet2015,Duncan2016,Ghimenti2023}.
The two directions of the added drift give the same relaxation rates and the same statistical error of long time averages.
The direction matters only in the first part of a run, which still depends on the initial distribution.
By Eq.~\eqref{eq:S-kl}, the direction with the smaller $|a(\pm\kappa;T)|$ reaches every late-time value of the Kullback--Leibler divergence earlier, by the time $|\ln|a(\kappa;T)/a(-\kappa;T)||/r$.
For the hot start of Fig.~1, the computed ratio is $a(3;T_h)/a(-3;T_h)=0.30$ on $320^2$ cells.
The direction $\kappa=+3$ therefore reaches every late-time value earlier than the direction $\kappa=-3$, by the time $1.2/r$.

\emph{Non-normal generators.}
An operator that does not commute with its adjoint is called non-normal.
By Eq.~(A1), the generator and the adjoint of the generator obey $\Lk\Lk^\dagger-\Lk^\dagger\Lk=-2\kappa(L_0G-GL_0)$.
For $\kappa\neq0$, the generator is therefore non-normal exactly when the two parts $L_0$ and $G$ do not commute.
If $L_0$ and $G$ commute, $G$ maps every eigenspace of $L_0$ into the same eigenspace.
The generator is then normal, and $\ell_\kappa=\rho_\kappa=\ell_{-\kappa}$.
The amplitudes of a start are then the same at $+\kappa$ and at $-\kappa$.
Opposite outcomes therefore require that $L_0$ and $G$ do not commute.
The circulation then couples modes of $L_0$ with different rates.
Non-normal dynamics is known to delay relaxation at unchanged relaxation rates~\cite{Longhi2025}.
In many-body systems near equilibrium, non-normal dynamics can allow a strict componentwise Mpemba effect, in which the hotter state is larger in every degree of freedom at the start and still relaxes faster~\cite{BenAbdallah2026}.

\emph{Thermal starts.}
A thermal start has two equivalent forms.
The first form is $p_T\propto\pi^{\eta}$, with $\eta=\Tb/T$.
The second form is $p_T=\pi w_T/\avg{w_T}$, with the weight $w_T=\e^{\beta U}\propto\pi^{\eta-1}$ and $\beta=1/(\kB\Tb)-1/(\kB T)$.
A start hotter than the bath has $\beta>0$, and a start colder than the bath has $\beta<0$.
For two starts hotter than the bath we write $T_h>T_c>\Tb$.
For two starts colder than the bath we write $T_{\rm far}<T_{\rm near}<\Tb$.

\emph{Order of two thermal starts at the initial time.}
A stochastic map sends every probability distribution to a probability distribution, as one step of a Markov chain does.
A distance to $\pi$ is called monotone if no stochastic map that leaves $\pi$ unchanged increases the distance.
The total-variation distance is monotone.
Every $f$-divergence $\int\pi\,\Phi(p/\pi)\,\dd\x$, with a convex function $\Phi$ and $\Phi(1)=0$, is monotone.
We prove the following statement for $\Tb<T_c<T_h$ and every non-constant $U$, on each of the two state spaces.
At $t=0$ the hot start is at least as far from $\pi$ as the cold start in every monotone distance.
The hot start is strictly farther in the total-variation distance, and in every $f$-divergence with a strictly convex $\Phi$ that is finite at $p_{T_h}$.
For discrete energy levels, Ref.~\cite{VanVu2025} proved the same order in every monotone distance.
\begin{prf}
We construct a stochastic map that leaves $\pi$ unchanged and maps $p_{T_h}$ to $p_{T_c}$.
Let $g_h=p_{T_h}/\pi$ and $g_c=p_{T_c}/\pi$.
Both functions increase with $U$ and have the average $1$ in the steady state, and the ratio $g_h/g_c$ also increases with $U$.
The two functions therefore cross at one energy $u_0$, where both functions have the same value $s$.
Below $u_0$, $g_h<g_c$, and above $u_0$, $g_h>g_c$.
At every energy, $g_c$ lies between $s$ and $g_h$.
We define $\alpha=(g_c-s)/(g_h-s)$, with $\alpha=1$ at $U=u_0$, so that $0\le\alpha\le1$.
The map keeps the state with the probability $\alpha$.
With the probability $1-\alpha$, the map replaces the state by a state drawn from the distribution $\nu=\pi(1-\alpha)/\avg{1-\alpha}$.
The map sends a density $p$ to $\alpha p+\nu\int(1-\alpha)\,p\,\dd\x$.
The map leaves $\pi$ unchanged, because $\alpha\pi+\nu\avg{1-\alpha}=\pi$.
The map sends $p_{T_h}=\pi g_h$ to $\pi[s+\alpha(g_h-s)]=\pi g_c=p_{T_c}$, because $(1-\alpha)(g_h-s)=g_h-g_c$ has zero average in the steady state.
A monotone distance is therefore not larger for $p_{T_c}$ than for $p_{T_h}$.
In the total-variation distance the order is strict.
The distance of $p_{T_c}$ from $\pi$ equals the excess probability of $p_{T_c}$ on a set of high energies $\{U>u_A\}$, where $u_A$ is the energy at which $p_{T_c}=\pi$, and $p_{T_h}$ has a larger excess probability on the same set.
In an $f$-divergence with a strictly convex $\Phi$ the order is also strict.
Wherever $U\neq u_0$, strict convexity gives $\Phi(g_h)-\Phi(g_c)>\Phi'(g_c)(g_h-g_c)\ge\Phi'(s)(g_h-g_c)$, and the average of the right-hand side in the steady state is zero.
\end{prf}
For two starts colder than the bath, the same proof holds with $T_{\rm far}$ in place of $T_h$, with $T_{\rm near}$ in place of $T_c$, and with a set of low energies $\{U<u_A\}$.

\emph{Definition of the Mpemba effect and classification of pairs.}
In a distance to $\pi$, the Mpemba effect has two conditions.
First, the hot start is farther from $\pi$ than the cold start at $t=0$.
Second, the hot start is closer to $\pi$ than the cold start at all times after some time.
For thermal starts, the preceding paragraph proves the first condition.
A crossing of the two distance curves does not prove the second condition, because the two curves may cross several times before late times.
We classify every pair $(T_h,T_c)$ in the figures and the tables with the quantity $M(\kappa)=a(\kappa;T_h)^2-a(\kappa;T_c)^2$.
The Mpemba effect occurs at $\kappa$ if $M(\kappa)<0$ and does not occur if $M(\kappa)>0$.
The two directions have opposite outcomes if $M(\kappa)$ and $M(-\kappa)$ have opposite signs.
If $M(\kappa)=0$, faster modes decide the order.
The rule also applies when an amplitude is zero.
A strong-Mpemba temperature $T^\ast\neq\Tb$ is a solution of $a(\kappa;T^\ast)=0$, and $\beta^\ast$ is the value of $\beta$ at $T^\ast$.

\section{S2.\texorpdfstring{\quad}{ }Energy profile}\label{sec:profile}

\emph{Definitions.}
For a function $f$ of the position, $Pf$ is the average of $f$ in the steady state over all points with the same energy, $(Pf)(\x)=\E_\pi[f\,|\,U=U(\x)]$.
On the line of constant energy $U=u$, the average has the weight $\dd l/|\nabla U|$, where $\dd l$ is the arc length along the line.
A particle that moves only with the circulation has the speed $|\kappa||\nabla U|$.
The weight is therefore proportional to the time that the particle spends on each piece of the line.
The energy profile of the slowest mode is $\lbar_\kappa(u)=(P\ell_\kappa)(u)$.
The energy distribution of a thermal start is $\nu_T(u)=\int p_T\,\delta(U-u)\,\dd\x$, which is the probability density of the energy in the thermal start.
We write $\psi_s$ for the slowest mode without circulation, with $L_0\psi_s=-r_s\psi_s$ and $\nrm{\psi_s}=1$.
We assume that $-r_s$ is a simple and isolated eigenvalue of $L_0$, and we write $r_s'>r_s$ for the next rate without circulation.

\begin{thm}{1}
Assume the assumption on the slowest mode of Sec.~S1.
(a)~The amplitude of a thermal start is
\begin{equation}
a(\kappa;T)=\int\dd u\,\nu_T(u)\,\lbar_\kappa(u) .
\label{eq:S-profile}
\end{equation}
(b)~Assume in addition that the circulation moves probability only along lines of constant energy, so that $G\varphi(U)=0$ for every function $\varphi$.
(i)~If $L_0$ and $P$ commute, a thermal start evolves into the same density at $+\kappa$ and at $-\kappa$ at all times.
(ii)~If $\psi_s$ depends on $\x$ only through $U$, then $a(\kappa;T)=a(-\kappa;T)$ for every $T$.
\end{thm}
By part~(a), the amplitudes of the two directions differ only through the difference of the energy profiles, $\lbar_\kappa-\lbar_{-\kappa}$.
By part~(b), opposite outcomes have two necessary conditions.
First, $L_0$ and $P$ do not commute.
Second, for a pair with $M(\pm\kappa)\neq0$, the function $\psi_s$ varies between points of equal energy.
The additional assumption of part~(b) holds for Eq.~(1).
The additional assumption also holds for a jump process in which every loop of the circulation connects states of one energy.

\begin{prf}
(a)~The function $q_T$ depends on $\x$ only through $U$, so $\ipp{\ell_\kappa}{q_T}=\ipp{P\ell_\kappa}{q_T}$.
We write the integral over $\x$ as an integral over the energy $u$ and over the line of constant energy $U=u$, with $\dd\x=\dd u\,\dd l/|\nabla U|$.
The result is Eq.~\eqref{eq:S-profile} minus the same integral with the energy distribution of the steady state in place of $\nu_T$.
The subtracted integral is zero, because $\ell_\kappa$ has zero average in the steady state.
(b)(i)~If $L_0$ and $P$ commute, $L_0$ maps every function of $U$ to a function of $U$.
The operator $G$ maps every function of $U$ to zero.
On the functions of $U$, the generators $\Lk$ and $\Lmk$ therefore both act as $L_0$.
The function $q_T$ is a function of $U$, so $q_T$ evolves in the same way at $+\kappa$ and at $-\kappa$.
(b)(ii)~If $\psi_s$ is a function of $U$, then $G\psi_s=0$, and $\psi_s$ is an eigenfunction of $\Lk$ and of $\Lmk$ with the eigenvalue $-r_s$.
The functions orthogonal to $1$ and to $\psi_s$ form a space that $\Lk$ and $\Lmk$ map into the same space.
For a real function $f$ of the space, $\ipp{f}{Gf}=0$, so $\ipp{f}{L_{\pm\kappa}f}\le-r_s'\nrm{f}^2$.
The evolution on the space therefore decays at least as fast as $\e^{-r_s't}$.
The assumption on the slowest mode then holds for every $\kappa$, with $r=r_s$ and $\ell_{\pm\kappa}=\rho_{\pm\kappa}=\psi_s$.
\end{prf}

\emph{Physical reading.}
A direct calculation from Eq.~(1) with It\^o's formula gives the change of the energy $U$ of the particle.
The energy changes at the mean rate $\mu(\kB\Tb\Delta U-|\nabla U|^2)$ and fluctuates with the variance rate $2\mu\kB\Tb|\nabla U|^2$, both evaluated at the position of the particle.
The circulation moves probability along the lines of constant energy, in one sense at $+\kappa$ and in the opposite sense at $-\kappa$.
The motion along a line of constant energy changes the rate at which the energy decreases, and the well that the particle reaches, only if $|\nabla U|$ or $\Delta U$ varies along the line.
The two directions therefore give different amplitudes only if $|\nabla U|$ or $\Delta U$ varies between points of equal energy, and only if $\psi_s$ also varies between points of equal energy.
In odd-diffusive fluids, whose particles move partly perpendicular to an applied force, a circulating flow of probability redistributes the density during relaxation~\cite{Abdoli2026}.

\section{S3.\texorpdfstring{\quad}{ }Mirror symmetry}\label{sec:mirror}

\emph{Definition.}
A mirror of a landscape is a reflection or a glide reflection $\sigma$ of the plane that leaves the landscape unchanged, $U(\sigma\x)=U(\x)$.
A glide reflection is a reflection across a line followed by a translation along the line.
On a periodic landscape, a mirror must also map the lattice of unit cells onto the same lattice.
A mirror of a jump process is a relabeling $\sigma$ of the states that keeps the steady state and the conductances, $\pi_{\sigma(i)}=\pi_i$ and $c_{\sigma(i)\sigma(k)}=c_{ik}$, and reverses the circulation, $J_{\sigma(i)\sigma(k)}=-J_{ik}$.

\begin{thm}{2}
Assume that the landscape, or the jump process, has a mirror $\sigma$, and that the start is unchanged by $\sigma$.
Then the density at time $t$ at $-\kappa$ is the mirror image of the density at time $t$ at $+\kappa$.
The total-variation distance to $\pi$ and every $f$-divergence to $\pi$ are the same for both directions at every time.
\end{thm}
Every thermal start is unchanged by $\sigma$, because a thermal start is a power of the steady state, $p_T\propto\pi^{\eta}$, and $\sigma$ leaves the steady state unchanged.
On a landscape with a mirror, every pair of thermal starts therefore has the same outcome at both directions.
The theorem does not use the assumption on the slowest mode.
The theorem does not cover a start that $\sigma$ changes.
\begin{prf}
The linear part of a reflection reverses the orientation of the plane, $\sigma J\sigma^{-1}=-J$.
The gradient of the landscape obeys $\nabla U(\sigma\x)=\sigma\nabla U(\x)$.
In the units of Sec.~S1, the mirror image $\sigma\x_t$ of a trajectory $\x_t$ at $+\kappa$ therefore obeys $\dd(\sigma\x_t)=-(I-\kappa J)\nabla U(\sigma\x_t)\,\dd t+\sqrt{2\Tb}\,\dd(\sigma\bm{W}_t)$.
The process $\sigma\bm{W}_t$ is again a Wiener process, so the mirror image of a trajectory at $+\kappa$ is a trajectory at $-\kappa$.
For a jump process, the rate from $\sigma(i)$ to $\sigma(k)$ at $-\kappa$ equals the rate from $i$ to $k$ at $+\kappa$.
The start is unchanged by $\sigma$, so the density at $-\kappa$ is the mirror image of the density at $+\kappa$ at every time.
The steady state is also unchanged by $\sigma$, and the two distances do not change when both densities are reflected.
\end{prf}

The proof of Theorem~2 uses only a transformation that maps the dynamics at one direction onto the dynamics at the other direction and leaves the start and the distance unchanged.
The same argument therefore applies to the exchange of the two reservoirs in Ref.~\cite{Yan2026}, for initial states that the exchange leaves unchanged.
Reference~\cite{Yan2026} states the same restriction.

\section{S4.\texorpdfstring{\quad}{ }Weak circulation}\label{sec:weak}

\begin{thm}{3}
Assume that $-r_s$ is a simple and isolated eigenvalue of $L_0$, that the slowest mode of $\Lk$ stays real and simple for small $|\kappa|$, and that $G$ is bounded relative to $L_0$.
The last assumption holds on the torus and for jump processes.
Then $\ell_{\pm\kappa}=\psi_s\pm\kappa\ell_1+O(\kappa^2)$, where $\ell_1$ solves $(L_0+r_s)\ell_1=-G\psi_s$ with $\ipp{\psi_s}{\ell_1}=0$.
The rate $r$ is an even function of $\kappa$.
The amplitude of a thermal start is
\begin{equation}
a(\pm\kappa;T)=a_0\pm\kappa a_1+\kappa^2a_2+O(\kappa^3) ,
\label{eq:S-expansion}
\end{equation}
with the same coefficients $a_0$, $a_1$, and $a_2$ for both directions and with $a_1=\ipp{\ell_1}{q_T}$.
\end{thm}
\begin{prf}
Under the assumptions, $\Lk$ is a holomorphic family of type~(A)~\cite[Sec.~VII-2]{Kato1995}.
The perturbation theory of a simple eigenvalue~\cite[Theorem~VII-1.8]{Kato1995} then makes $\ell_\kappa$ a real-analytic function of $\kappa$ near $\kappa=0$.
Inserting the expansion of $\ell_\kappa$ into $\Lk\ell_\kappa=-r\ell_\kappa$ gives the equation for $\ell_1$ at first order in $\kappa$.
The rate $r$ is even in $\kappa$, because the eigenvalues are the same for both directions (Appendix~A).
With the normalization of Appendix~A, $\nrm{\ell_\kappa}^2-\nrm{\rho_\kappa}^2=4\kappa\ipp{\psi_s}{\ell_1}+O(\kappa^2)$ must be zero, which gives $\ipp{\psi_s}{\ell_1}=0$.
By Eq.~(5), $\rho_\kappa=\ell_{-\kappa}$, so one function of $\kappa$ gives the amplitudes of both directions.
\end{prf}

\emph{The first-order coefficient.}
Let $\psi_m$ be the orthonormal eigenfunctions of $L_0$, with $L_0\psi_m=-r_m\psi_m$ and $\psi_0=1$.
The first-order coefficient is a sum over the modes other than the slowest mode,
\begin{equation}
a_1=\sum_{m\neq s}c_m\,C_m\,W_m .
\label{eq:S-sum}
\end{equation}
The first factor, $c_m=\ipp{\psi_m}{q_T}$, is the coefficient of mode $m$ in the thermal start.
The second factor, $C_m=\ipp{\psi_m}{G\psi_s}$, is the matrix element of the circulation between the slowest mode and mode $m$.
The third factor, $W_m=1/(r_m-r_s)$, is largest for the modes whose rates are closest to $r_s$.
Equation~\eqref{eq:S-sum} follows from the inner product of $(L_0+r_s)\ell_1=-G\psi_s$ with $\psi_m$.
The sum has no term $m=s$, because $C_s=0$ by the antisymmetry of $G$ and because $\ipp{\psi_s}{\ell_1}=0$.
The sum has no term $m=0$, because $c_0=0$.

\begin{thm}{4}
Assume that $a_0$ has a zero at $\beta_0^\ast\neq0$, with $\partial_\beta a_0\neq0$ at $\beta_0^\ast$.
For small $|\kappa|$, each direction then has exactly one strong-Mpemba point near $\beta_0^\ast$, at
\begin{equation}
\beta^\ast(\pm\kappa)=\beta_0^\ast\mp\kappa\,\frac{a_1}{\partial_\beta a_0}+\kappa^2\beta_2+O(\kappa^3) .
\label{eq:S-split}
\end{equation}
The coefficients $a_1$ and $\partial_\beta a_0$ are evaluated at $\beta_0^\ast$, and $\beta_2$ is the same for both directions.
\end{thm}
The two strong-Mpemba points of the two directions therefore move apart at first order in $\kappa$.
The midpoint of the two points moves at second order in $\kappa$.
The condition $\beta_0^\ast\neq0$ excludes the bath temperature, where the amplitude is zero for every $\kappa$.
\begin{prf}
By Theorem~3, the amplitude is one analytic function of $\kappa$ and $\beta$ for both directions.
The implicit function theorem gives the zero of the function near $\beta_0^\ast$.
\end{prf}

\emph{Width of the switching region.}
We fix the cold start at $\beta_c$ and vary the hot start $\beta_h$.
Let $M_0(\beta_h)=a_0(\beta_h)^2-a_0(\beta_c)^2$.
At $\kappa=0$, a simple zero $\beta_h^0$ of $M_0$ separates the hot starts with the Mpemba effect from the hot starts without the Mpemba effect.
We call $\beta_h^0$ a boundary point.
\begin{thm}{5}
For small $|\kappa|$, $M(\pm\kappa)=M_0\pm2\kappa X+O(\kappa^2)$, with $X=[a_0a_1]_{\beta_h}-[a_0a_1]_{\beta_c}$ and with the same term of order $\kappa^2$ for both directions.
Assume that $\partial_{\beta_h}M_0\neq0$ and $X\neq0$ at the boundary point $\beta_h^0$.
Then the boundary of the Mpemba effect at $\pm\kappa$ lies at $\beta_h^0\mp2\kappa X/\partial_{\beta_h}M_0+\kappa^2\beta_{h,2}+O(\kappa^3)$, with the same $\beta_{h,2}$ for both directions.
The hot starts between the two boundaries have opposite outcomes.
The interval between the two boundaries has the width
\begin{equation}
w=\frac{4|\kappa X|}{|\partial_{\beta_h}M_0|}+O(|\kappa|^3) .
\label{eq:S-width}
\end{equation}
\end{thm}
We quote the width as the dimensionless number $\kB\Tb w$.
The theorem excludes three kinds of points.
The first kind has $\partial_{\beta_h}M_0=2a_0\,\partial_\beta a_0=0$, which holds at a strong-Mpemba point and at an extremum of $a_0$.
The extrema of $a_0$ include the points where the boundary reaches the diagonal $T_c=T_h$.
The second kind has $X=0$.
The third kind is a zero of $M_0$ that is not simple.
\begin{prf}
Inserting Eq.~\eqref{eq:S-expansion} into $M(\kappa)=a(\kappa;T_h)^2-a(\kappa;T_c)^2$ gives the expansion of $M(\pm\kappa)$.
The term of order $\kappa^2$ is $\kappa^2\bigl([a_1^2+2a_0a_2]_{\beta_h}-[a_1^2+2a_0a_2]_{\beta_c}\bigr)$ for both directions.
Solving $M(\pm\kappa)=0$ for $\beta_h$ near $\beta_h^0$ gives the two boundaries.
The terms of order $\kappa^2$ of the two boundaries are equal, so the width has no term of order $\kappa^2$.
\end{prf}

\emph{Consequence for weak circulation.}
For small $|\kappa|$, a pair has opposite outcomes only if $|M_0|<2|\kappa X|+O(\kappa^2)$.
The pairs with opposite outcomes therefore lie in a band around a boundary of the Mpemba effect at $\kappa=0$, and the width of the band is proportional to $|\kappa|$.
Inside the band, $|M(\pm\kappa)|<4|\kappa X|+O(\kappa^2)$.
A landscape without a boundary in the computed temperature range has no switching region at small $|\kappa|$.

\begin{figure}[t]
\includegraphics[width=\textwidth]{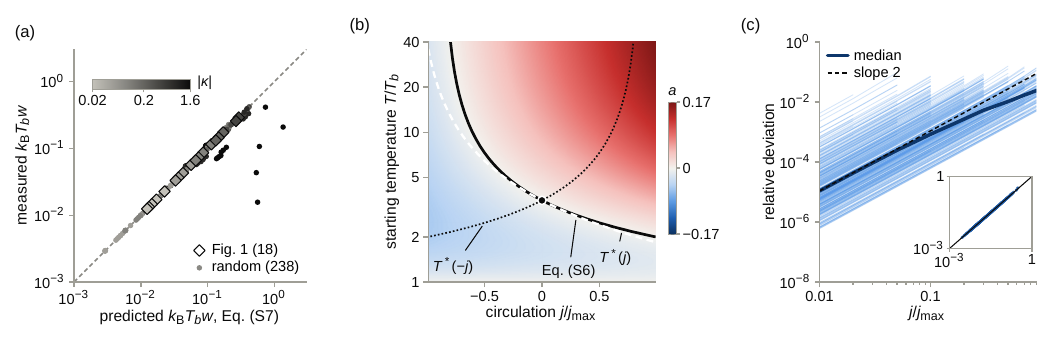}
\caption{The first-order laws for weak circulation agree with the computed widths and splittings, and the deviations of the splittings grow as the square of the strength of the circulation.
(a)~Measured width $\kB\Tb w$ of the switching region against the width predicted by Eq.~\eqref{eq:S-width}, on logarithmic axes.
Gray dots are the 238 widths from the 24 random landscapes of ensemble~B, computed on $96^2$ cells.
Diamonds are the 18 widths on the landscape of Fig.~1, computed on $320^2$ cells.
The gray level of a marker gives $|\kappa|$, from $0.02$ to $1.6$.
The dashed line marks equality.
The points away from the dashed line have $|\kappa|\ge0.8$, except one point at $|\kappa|=0.1$.
(b)~Ring of three states of Sec.~S5.
The color gives the amplitude $a$ of the slowest mode of a thermal start, with the normalization of Appendix~A, against the circulation $j/j_{\max}$ and the starting temperature $T/\Tb$.
The black curve is the strong-Mpemba temperature $T^\ast(j)$, where $a=0$.
The white dashed curve is the first-order prediction of Eq.~\eqref{eq:S-split}.
The dotted curve is the mirror image $T^\ast(-j)$ of the black curve.
The black curve and the dotted curve meet only at $j=0$, so $T^\ast(j)\neq T^\ast(-j)$ for $j\neq0$.
The dot marks $T^\ast_0=3.51\,\Tb$ at $j=0$.
(c)~Test of Eq.~\eqref{eq:S-split} on 500 random rings (Sec.~S5).
The vertical axis is the relative deviation $|\text{measured}/\text{predicted}-1|$ of the half-splitting, and the horizontal axis is $j/j_{\max}$.
Both axes are logarithmic.
Each thin line is one ring, for the first 300 rings in the order in which the rings were drawn.
The bold line is the median over all 500 rings, taken at each $j$ over the rings in which both strong-Mpemba points were found.
The dashed line has the slope $2$.
The inset shows the measured against the predicted half-splitting $\kB\Tb|\beta^\ast(j)-\beta^\ast(-j)|/2$ at $j=0.05\,j_{\max}$, with one dot per ring and the line of equality.}
\label{figS-weak}
\end{figure}

\emph{Numerical tests.}
We tested Eqs.~\eqref{eq:S-split} and \eqref{eq:S-width} on two ensembles of 24 random landscapes each (Sec.~S7).
Every landscape of ensemble~S has a strong-Mpemba point without circulation.
Every landscape of ensemble~B has a boundary of the Mpemba effect without circulation, and we use four boundary points per landscape.
We computed the amplitudes at $|\kappa|=0.05$, $0.1$, $0.2$, $0.4$, $0.8$, and $1.6$ on $96^2$ cells.
For ensemble~S, the measured half-splitting is half the difference of the strong-Mpemba points of the two directions, and the predicted half-splitting is the first-order term of Eq.~\eqref{eq:S-split}.
The median of the ratio of the measured to the predicted half-splitting is $0.999$ at $|\kappa|=0.05$, $0.978$ at $|\kappa|=0.2$, and $0.537$ at $|\kappa|=1.6$.
For ensemble~B, the measured width is the distance of the boundaries of the two directions, and the predicted width is the first term of Eq.~\eqref{eq:S-width}.
The median of the ratio of the measured to the predicted width is $1.000$ at $|\kappa|=0.05$, $0.991$ at $|\kappa|=0.2$, and $0.531$ at $|\kappa|=1.6$.
The deviations at $|\kappa|=0.8$ and $1.6$ come from terms of higher order.
Figure~\ref{figS-weak}(a) compares the measured and the predicted widths of 256 cases: 238 widths of ensemble~B and 18 widths on the landscape of Fig.~1 (Sec.~S7).
Of the 256 widths, 225 lie within $10\%$ of the prediction.
The 18 widths on the landscape of Fig.~1 lie within $3.3\%$ of the prediction.
Section~S5 repeats the test of Eq.~\eqref{eq:S-split} on 500 random rings [Fig.~\ref{figS-weak}(c)].

\section{S5.\texorpdfstring{\quad}{ }The three-state ring}\label{sec:ring}

\emph{The ring.}
A circulation needs a closed loop of states, so the smallest jump process with a circulation has three states in a ring.
State $k$ has the energy $E_k$ and the steady-state probability $\pi_k\propto\e^{-E_k/\kB\Tb}$.
The ring is the jump process of Sec.~S1 with $\kappa=j$ and $J_{12}=J_{23}=J_{31}=1$.
In the steady state, the flux between two neighboring states is $c_{ik}+j$ in the sense $1\to2\to3\to1$ and $c_{ik}-j$ in the opposite sense.
The rate from state $i$ to the next state $i+1$ of the sense $1\to2\to3\to1$ is therefore $(c_{i,i+1}+j)/\pi_i$, and the rate from state $i+1$ back to state $i$ is $(c_{i,i+1}-j)/\pi_{i+1}$.
All rates are non-negative for $|j|\le j_{\max}$, where $j_{\max}$ is the smallest of the three conductances.
For a fixed $j\neq0$, the steady state of the ring is a nonequilibrium steady state (Sec.~S1).
We selected the ring with the energies $(E_1,E_2,E_3)=(0,0.295,3.252)\,\kB\Tb$ and the conductances $(c_{12},c_{23},c_{31})=(0.242,0.095,0.540)$.
The selected ring has $j_{\max}=0.095$ and $(\pi_1,\pi_2,\pi_3)=(0.5608,0.4175,0.0217)$.
All results for rings are computed from the exact eigenvalues and eigenvectors of the $3\times3$ generator.
All eigenvalues of the selected ring are real for $|j|\le j_{\max}$.

\emph{Strong-Mpemba temperatures.}
By Eq.~(4), with a sum in place of the integral, the amplitude of a thermal start on the ring is $a(\pm j;T)=\sum_kp_T(k)\,\ell_{\pm j}(k)$, with $p_T(k)\propto\e^{-E_k/\kB T}$.
A strong-Mpemba temperature $T^\ast(\pm j)\neq\Tb$ of the direction $\pm j$ is therefore a solution of
\begin{equation}
\sum_{k=1}^{3}\ell_{\pm j}(k)\,\e^{-E_k/\kB T^\ast}=0 .
\label{eq:S-ring}
\end{equation}
Without circulation, the solution is $T^\ast_0=3.51\,\Tb$.
At $j=+j_{\max}/2$ the solution is $T^\ast(+j)=2.48\,\Tb$, and at $j=-j_{\max}/2$ the solution is $T^\ast(-j)=7.29\,\Tb$.
Figure~\ref{figS-weak}(b) shows the amplitude and the strong-Mpemba temperature $T^\ast(j)$ for $-j_{\max}\le j\le j_{\max}$.
The strong-Mpemba temperature $T^\ast(j)$ becomes infinite at $j=-0.854\,j_{\max}$.
The black curve of Fig.~\ref{figS-weak}(b) leaves the plotted range, which ends at $40\,\Tb$, at a smaller $|j|$.

\emph{Why the reversal changes the left eigenfunction.}
We write $k_{31}$ and $k_{32}$ for the rates from state 3 to state 1 and from state 3 to state 2.
The third row of the eigenvalue equation $L_{\pm j}\ell_{\pm j}=-r\ell_{\pm j}$ gives the left eigenfunction in state 3,
\begin{equation}
\ell_{\pm j}(3)=\frac{k_{31}\,\ell_{\pm j}(1)+k_{32}\,\ell_{\pm j}(2)}{k_{31}+k_{32}-r} ,
\label{eq:S-row3}
\end{equation}
with the rates of the direction $\pm j$.
The value $\ell_{\pm j}(3)$ is therefore close to an average of $\ell_{\pm j}(1)$ and $\ell_{\pm j}(2)$, with weights equal to the fractions of the jumps out of state 3 that go to state 1 and to state 2.
At $j=\pm j_{\max}/2$ the two coefficients of Eq.~\eqref{eq:S-row3} add up to $1.049$.
At $j=+j_{\max}/2$, the particle leaves state 3 at the rate $27.07$ to state 1 and at the rate $2.19$ to state 2, so $7.5\%$ of the jumps out of state 3 go to state 2.
The left eigenfunction is $\ell_{+j}=(0.851,-1.182,0.733)$.
At $j=-j_{\max}/2$, the two rates are $22.70$ and $6.57$, so $22.4\%$ of the jumps out of state 3 go to state 2, and $\ell_{-j}(3)=0.423$.
The slowest mode mainly measures the imbalance between states 1 and 2, because $\ell(1)>0$ and $\ell(2)<0$.
State 3 has the highest energy, so a hot start gives state 3 more probability than the steady state does.
The reversal changes the fractions of the probability of state 3 that go to state 1 and to state 2.
The reversal therefore changes the contribution of the excess probability of state 3 to the amplitude of the hot start.

\emph{Two examples at $j=\pm j_{\max}/2$.}
For the pair $T_h=1.75\,\Tb$ and $T_c=1.48\,\Tb$, $M(+j)<0$ and $M(-j)>0$.
The Mpemba effect therefore occurs at $+j$ and does not occur at $-j$.
The second example is the hot start $T_h=4.25\,\Tb$, which lies between the strong-Mpemba temperatures of the two directions, $T^\ast(+j)<T_h<T^\ast(-j)$.
The amplitudes of the hot start are $a(+j;T_h)=+0.0376$ and $a(-j;T_h)=-0.0174$, with the normalization of Appendix~A.
One thermal start therefore has amplitudes of opposite sign for the two directions.

\emph{Random rings.}
We tested Eq.~\eqref{eq:S-split} on 500 random rings.
We drew rings with the random seed 2026.
The energies of a ring are $E_1=0$ and two values $E_2$ and $E_3$ drawn uniformly between $0$ and $4\,\kB\Tb$.
Each of the three conductances is drawn log-uniformly between $0.05$ and $1$.
We accepted a ring if two conditions hold at $j=0$.
First, the second rate is at least $1.5$ times the slowest rate.
Second, $a_0$ has exactly one zero $\beta_0^\ast$, with $0.05<\beta_0^\ast\kB\Tb<0.9$.
We accepted 500 rings out of 19\,022 draws.
For each accepted ring we searched the strong-Mpemba points of the two directions in an interval around $\beta_0^\ast$, at $j/j_{\max}=0.01$, $0.02$, $0.05$, $0.1$, $0.2$, $0.3$, $0.5$, $0.7$, and $0.9$.
The measured half-splitting is half the difference of the two strong-Mpemba points, and the predicted half-splitting is the first-order term of Eq.~\eqref{eq:S-split}.
The median of the ratio of the measured to the predicted half-splitting is $1.00001$ at $j/j_{\max}=0.01$, $1.00025$ at $0.05$, $1.0027$ at $0.2$, and $1.024$ at $0.9$.
Each median is taken over the rings in which both strong-Mpemba points were found in the interval.
Both points were found in 499 rings at $j/j_{\max}=0.01$ and in 150 rings at $0.9$.
For each of the 441 rings with both points at $j/j_{\max}=0.01$, $0.02$, $0.05$, and $0.1$, we fitted the growth of $|\text{measured}/\text{predicted}-1|$ with $j$ by a power law [Fig.~\ref{figS-weak}(c)].
The median exponent is $2.001$, and the quartiles are $2.000$ and $2.003$.
The exponent $2$ is expected, because the terms of order $j^2$ of the two directions cancel in the half-splitting.
The code archive (Sec.~S7) gives the search interval and the stored result of every ring.

\section{S6.\texorpdfstring{\quad}{ }Measurement and realizations}\label{sec:measure}

\emph{Skyrmions: reversal of the field.}
Appendix~B uses the statement that the magnetic energy of the film does not change if the magnetization $\bm{m}$ and the applied field $\bm{B}$ are reversed together.
We write $E[\bm{m};\bm{B}]$ for the magnetic energy, which is the sum of five terms.
The first four terms are the exchange energy, the Dzyaloshinskii--Moriya energy, the anisotropy energy, and the demagnetization energy.
The exchange energy is quadratic in the spatial derivatives of $\bm{m}$.
The Dzyaloshinskii--Moriya energy is bilinear in $\bm{m}$ and the spatial derivatives of $\bm{m}$.
The demagnetization energy is bilinear in $\bm{m}$.
Local variations of the anisotropy, the exchange and the Dzyaloshinskii--Moriya interaction can produce the pinning~\cite{Gruber2022}.
None of the four terms changes when $\bm{m}$ is replaced by $-\bm{m}$.
The fifth term is the Zeeman energy, which is proportional to $\bm{m}\cdot\bm{B}$.
The Zeeman energy changes sign when $\bm{m}$ is reversed and changes sign again when $\bm{B}$ is reversed.
Therefore $E[-\bm{m};-\bm{B}]=E[\bm{m};\bm{B}]$.
An experiment must take two practical points into account.
A reversal of the field can destroy the skyrmion, and the skyrmion must then be nucleated again.
The pinning of the film can depend on the history of the field.
The landscape and the mobility must therefore be measured separately for each direction of the field.

\emph{Skyrmions: strength of the circulation.}
The measured Hall angles that the Letter quotes are $9^\circ\pm2^\circ$~\cite{Zeissler2020}, about $15^\circ$~\cite{Jiang2017}, more than $30^\circ$~\cite{Litzius2017}, and up to about $50^\circ$~\cite{Juge2019}.
The value of about $50^\circ$ was measured in Pt/Co/MgO, where the Hall angle rises with the velocity of the skyrmion~\cite{Juge2019}.
The largest of the quoted values, $\tan50^\circ=1.19$, lies just above the strength $|\kappa|=1.11$ that the pair of Fig.~1 needs for opposite outcomes (Sec.~S7).
In simulations with disorder, the Hall angle is zero at the onset of the motion, grows with the drive, and reaches the value without disorder, $\arctan(\mathcal{G}/\gamma)$, at strong drive~\cite{Reichhardt2016}.

\emph{Skyrmions: scales.}
For $d=1~\upmu$m, the landscape of Fig.~1 is a periodic array of square unit cells with the side $2\pi d=6.3~\upmu$m.
The minima of the three wells are $2.6$ to $3.0~\upmu$m apart, and the lowest barriers out of the three wells are between $1.4$ and $4.0\,\kB\Tb$ (Sec.~S7).
Pinning landscapes that were reconstructed from measured positions of skyrmions also have pinning energies comparable to the thermal energy~\cite{Gruber2022}.
In films with pinning, skyrmions diffuse over long times by thermally activated jumps over pinning barriers~\cite{Dohi2023,Zazvorka2019}.
The landscape $U$ already contains the barriers.
The unit of time $d^2/(\mu E_0)$ must therefore be obtained from the mobility inside one well, which the mean-square displacement at short times gives.
The mobility and $\kappa$ must be measured on the same film.
We therefore give no time scale in seconds.

\emph{Skyrmions: inertia and memory.}
Equation~(B1) neglects the mass of the skyrmion and the memory of the friction.
The neglect requires that the inertial time and the memory time are much shorter than every relaxation time.
Simulations show that the friction of a skyrmion depends on the frequency at high frequencies~\cite{Schutte2014}.
The overdamped description of Eq.~(1) has not been checked for a specific film.

\emph{Reweighting of a steady-state recording.}
We write $\E_{T,\kappa}$ for the average over trajectories that start from the thermal start $p_T$ and move at the circulation $\kappa$.
We write $\E_{\pi,\kappa}$ for the average over trajectories that start from the steady state $\pi$ and move at the circulation $\kappa$.
For a bounded function $f$ of the position, the two averages are related by
\begin{equation}
\E_{T,\kappa}[f(\x_t)]=\frac{\E_{\pi,\kappa}[w_T(\x_0)\,f(\x_t)]}{\avg{w_T}} ,
\label{eq:S-forward}
\end{equation}
where $\x_0$ and $\x_t$ are the positions at the times $0$ and $t$, and $w_T=\e^{\beta U}\propto\pi^{\eta-1}$ is the weight of Sec.~S1.
Equation~\eqref{eq:S-forward} follows from $p_T=\pi w_T/\avg{w_T}$.
Equation~\eqref{eq:S-forward} describes the relaxation with the transfer operator, which is the operator that propagates the ratio of a density to the steady-state density~\cite{Prinz2011}.
Reference~\cite{Prinz2011} assumes detailed balance, which is the absence of a net flow of probability in the steady state.
Equation~\eqref{eq:S-forward} does not need detailed balance~\cite{Wu2017,Klus2018}.
With the weight at the later time and the function at the earlier time, the average is
\begin{equation}
\E_{\pi,\kappa}[f(\x_0)\,w_T(\x_t)]=\avg{w_T}\,\E_{T,-\kappa}[f(\x_t)] ,
\label{eq:S-backward}
\end{equation}
because $C^\kappa_{fw_T}(t)=C^{-\kappa}_{w_Tf}(t)$ by Eq.~(A1)~\cite{Lelievre2013,DaCosta2023}.

\emph{Conditions and limits of the reweighting.}
The reweighting has two requirements.
The recording must start in the steady state, and the same dynamics must act during the whole recording.
The estimates from Eqs.~\eqref{eq:S-forward} and \eqref{eq:S-backward} have a finite variance if $\avg{w_T^2}$ is finite.
On a periodic landscape, $U$ is bounded and $\avg{w_T^2}$ is finite for every $T$.
The weights are a power of the steady state, $w_T\propto\pi^{\eta-1}$, so the measured histogram of the positions in the steady state gives the weights.
A separate calibration of $U$ and $\Tb$ is not needed.
Pinning landscapes of skyrmion films have been reconstructed from measured histograms of the positions~\cite{Gruber2022}.
The counting noise of the measured histogram $\hat\pi$ changes the logarithm of the weight by $(\eta-1)\,\delta\ln\hat\pi$.
The error of the weight is largest in regions that the particle rarely visits and for hot starts, which have a small $\eta$.

\emph{Duration of the recording for the pair of Fig.~1.}
We computed the duration of a recording that shows the opposite outcomes of the pair of Fig.~1 at $\kappa=\pm3$.
We simulated Eq.~(1) at $\kappa=+3$ on the landscape of Fig.~1.
We simulated 2000 independent trajectories that start in the steady state, each of the duration $400$, so the total duration is $8\times10^5$.
At regular intervals we recorded the well that contains the particle.
Section~S7 defines the three wells.
We formed all pairs of recorded points of one trajectory that are separated by the time $t$, for seven separations between $t=2$ and $t=10$.
From the pairs we estimated the probability of each well $b$ at the time $t$ in the relaxation from $p_T$,
\begin{equation}
\hat p_{T,b}(t)=\frac{\sum_nw_T(\x_{0,n})\,\mathbf{1}_b(\x_{t,n})}{\sum_nw_T(\x_{0,n})} ,
\label{eq:S-wells}
\end{equation}
where $\x_{0,n}$ and $\x_{t,n}$ are the first and the last point of pair $n$, and $\mathbf{1}_b$ is $1$ inside well $b$ and $0$ outside.
Equation~\eqref{eq:S-wells} is the estimate for the direction $+\kappa$.
For the direction $-\kappa$, the weight is evaluated at the last point and the well at the first point.
We define the well-count distance $\hat D=\frac{1}{2}\sum_b|\hat p_{T,b}(t)-\pi_b|$, where the probability $\pi_b$ of well $b$ in the steady state is estimated by the fraction of all recorded points in well $b$.
The test reports the Mpemba effect at one direction if $\hat D$ is smaller for the hot start than for the cold start.
We estimated the covariance of all estimates, including the estimates of $\pi_b$, with a bootstrap, which resamples the 2000 trajectories with replacement.
From the covariance we computed, for a recording of a target total duration, the probability that the test reports the outcomes of Fig.~1 at both directions.
We assumed Gaussian errors around the finite-volume values and a covariance inversely proportional to the total duration.
The weighted well probabilities of the simulation agree with the finite-volume values (Sec.~S7) within $1.5$ standard errors.
Of the seven separations, $t=3$ needs the shortest recording.
At $t=3$ the probability reaches $95\%$ at the total duration $1.26\times10^5$, in units of $d^2/(\mu E_0)$, for one unit cell of an array.
The computation uses the exact weights $\e^{\beta U}$.
The computation includes neither the noise of a measured histogram nor differences between unit cells or between the two directions of the field.
The code archive (Sec.~S7) gives the integration scheme, the time step, the recording interval, and the seven separations.
The archive also gives the sampling steps that lead from the covariance to the probability.

\emph{Duration for weak circulation.}
For small $|\kappa|$, every pair in the switching region has $|M(\pm\kappa)|<4|\kappa X|+O(\kappa^2)$ (Sec.~S4).
The difference of the two squared amplitudes, which decides the outcome, is therefore at most of order $|\kappa|$.
The statistical error of a weighted estimate at a fixed duration approaches the error at $\kappa=0$.
The required duration therefore grows at least as $\kappa^{-2}$ when $|\kappa|$ decreases.
We report a duration only for $|\kappa|=3$.

\emph{Feedback trap.}
A feedback trap measures the position of a particle in a fluid at regular intervals and applies a force that a controller computes from the measured position.
The controller chooses the sign of a programmed circulating force.
Feedback traps have imposed programmed potentials on single particles~\cite{Cohen2005,Jun2012,Jun2014}.
We propose the following protocol.
A two-dimensional feedback trap measures the position $\x_n$ at the times $n\Delta t$, where $\Delta t$ is the update interval.
Until the next measurement the trap applies the force $-\nabla U(\x_n)-\kappa J\nabla U(\x_n)$, in the units of Sec.~S1.
With a calibrated mobility and a calibrated thermal noise, the particle then obeys Eq.~(1), up to the error of the finite update interval.
To prepare a thermal start at the temperature $T$, the trap applies the potential $\eta U$, with $\eta=\Tb/T$, at $\kappa=0$ until the particle has reached the steady state of the potential $\eta U$.
The steady state of the potential $\eta U$ at the bath temperature is $p_T$.
At $t=0$ the trap switches to the potential $U$ and to the circulation $+\kappa$ or $-\kappa$.
The controller must apply a two-dimensional force that is not the gradient of a potential.
Reference~\cite{Cohen2005} states that the imposed force need not be the gradient of a potential, and the experiments of Ref.~\cite{Cohen2005} use only forces that are gradients of potentials.
We know of no experiment that applied a circulating force in a feedback trap.

\section{S7.\texorpdfstring{\quad}{ }Numerical methods and verification}\label{sec:numerics}

\emph{The landscape of Fig.~1.}
The landscape of Figs.~1 and 2(a) is periodic in the position $\x=(x,y)$, with the unit cell $[-\pi,\pi)^2$, and is a sum over three wells $b$,
\begin{equation}
U=-\sum_bD_b\exp\Big[-\frac{1-\cos\delta x_b}{w_{x,b}^2}-\frac{1-\cos\delta y_b}{w_{y,b}^2}-\varrho_b\,\frac{\sin\delta x_b\,\sin\delta y_b}{w_{x,b}\,w_{y,b}}\Big] ,
\label{eq:S-landscape}
\end{equation}
with $\delta x_b=x-x_b$ and $\delta y_b=y-y_b$.
Well $b$ has the center $(x_b,y_b)$, the depth $D_b$, the widths $w_{x,b}$ and $w_{y,b}$, and the tilt $\varrho_b$.
Table~\ref{tabS-landscape} lists the parameters.
The bath temperature is $\Tb=0.805715$.
The pair of Fig.~1 has $T_h=2.565785\,\Tb$ and $T_c=1.369073\,\Tb$, which the Letter rounds to $2.57\,\Tb$ and $1.37\,\Tb$.
The landscape has three minima.
The minimum of the right well lies at $(1.659,-0.821)$ with $U=-4.598$, the minimum of the upper well at $(0.156,1.314)$ with $U=-4.372$, and the minimum of the left well at $(-1.586,-0.828)$ with $U=-4.069$.
The lowest saddle point next to a minimum lies above the minimum by $1.41\,\kB\Tb$ for the left well, by $1.78\,\kB\Tb$ for the upper well, and by $3.96\,\kB\Tb$ for the right well.
The distances between the minima, measured to the nearest periodic copy, are $2.61$, $2.76$, and $3.04$.
We assign every cell of a grid of $160^2$ cells to a well.
From the cell we move to the lowest of the eight neighboring cells, and we repeat the move until no neighboring cell is lower.
The cell belongs to the well of the minimum at which the moves end.
The probabilities of the wells in the steady state are $\pi_b=0.363$ for the left well, $0.364$ for the upper well, and $0.273$ for the right well.

\begin{table}[t]
\caption{Parameters of the landscape of Figs.~1 and 2(a), which is defined in Eq.~\eqref{eq:S-landscape}.
Each row is one well $b$, with the center $(x_b,y_b)$, the depth $D_b$, the widths $w_{x,b}$ and $w_{y,b}$, and the tilt $\varrho_b$, in the units of Sec.~S1.
The bath temperature is $\Tb=0.805715$.}
\label{tabS-landscape}
\begin{ruledtabular}
\begin{tabular}{lccccc}
Well & $(x_b,y_b)$ & $D_b$ & $w_{x,b}$ & $w_{y,b}$ & $\varrho_b$\\
\hline
left & $(-1.599496,\,-0.846121)$ & $4.044603$ & $0.970528$ & $0.925401$ & $-0.365002$\\
right & $(1.656825,\,-0.820948)$ & $4.099377$ & $0.508808$ & $0.686707$ & $-0.580075$\\
upper & $(0.245285,\,1.367728)$ & $4.131458$ & $0.901728$ & $0.613788$ & $-0.414999$\\
\end{tabular}
\end{ruledtabular}
\end{table}

\emph{Random landscapes.}
A random landscape has three or four wells of the form of Eq.~\eqref{eq:S-landscape} and the bath temperature of the landscape of Fig.~1.
The centers are drawn uniformly in the unit cell, with no two centers closer than $2$.
The depths $D_b$ are drawn uniformly between $3.6$ and $4.6$, the widths between $0.5$ and $1$, and the tilts $\varrho_b$ between $-0.6$ and $0.6$.
We name a random landscape K3-$n$ or K4-$n$, where $n$ is the number of the draw and $3$ or $4$ is the number of wells.

\emph{Finite volumes.}
The finite-volume method replaces the motion in the plane by a jump process between the square cells of a periodic grid, with jumps between nearest neighbors only.
The cells have the side $h$.
The flux on each edge between two cells has two parts.
The first part is a symmetric conductance of the exponential-fitting type~\cite{Scharfetter1969}, with which the Boltzmann weights of the cells obey detailed balance exactly.
The second part is a net circulating flux $2\kappa J_{ik}$, which is the discrete curl of the stream function $\kappa\Tb\pi$ on the corners of the cells.
The circulating flux has zero discrete divergence, so the Boltzmann weights of the cells are the steady state for every $\kappa$.
In the coordinates $(p-\pi)/\sqrt{\pi}$, the density on the grid evolves with the matrix $\tilde L(\kappa)=\tilde L_0+\kappa A$, with a symmetric matrix $\tilde L_0$ and an antisymmetric matrix $A$.
The matrix $\tilde L(-\kappa)$ is therefore exactly the transpose of $\tilde L(\kappa)$.
A function $f$ on the cells corresponds to the vector $\sqrt{\pi}f$.
With this correspondence, $\tilde L(\kappa)$ represents the operator $\Lmk$ of Appendix~A, and $A$ represents $-G$.
Equations~(A1) and (5), the statements of Sec.~S4, and Theorem~2 for a mirror that is a symmetry of the grid therefore hold exactly on the grid.
Only the property $G\varphi(U)=0$ of Theorem~1 holds up to the error of the discretization.
All rates of the grid are non-negative up to a strength $|\kappa|$ that is proportional to the number of cells per side.
The limit is $|\kappa|=18$ for $320^2$ cells, and all computations stay within the limit.

\emph{Fourier method.}
As an independent check for the landscape of Fig.~1, we solve the equation $\partial_tq=\Lmk q$ of Appendix~A in Fourier space.
In the units of Sec.~S1 the equation is $\partial_tq=\Tb\Delta q+(-U_x-\kappa U_y)\,q_x+(-U_y+\kappa U_x)\,q_y$, where a subscript $x$ or $y$ is a partial derivative.
We compute the derivatives with fast Fourier transforms on $64^2$ modes, build the matrix of the operator, and compute all eigenvalues.
A computation on $80^2$ modes checks the result.
The Fourier method checks the slowest rate at $\kappa=0$ and at $|\kappa|=3$, and the ratios of the amplitudes at $\kappa=\pm3$ (Table~\ref{tabS-conv}).

\emph{Slowest modes and time evolution.}
The Arnoldi method is an iterative method for a few eigenvalues and eigenvectors of a large matrix.
For finite volumes we apply the Arnoldi method to the inverse of the matrix obtained by subtracting a real number, called the shift, from every diagonal element of $\tilde L$ (shift-and-invert).
The shift lies near the slowest eigenvalues, and the method gives the eigenvalues closest to the shift.
For the Fourier operator we use the implicitly restarted Arnoldi method.
We normalize the eigenvectors as in Appendix~A.
At each $\kappa$ we choose the sign so that $\ipp{\ell_\kappa+\rho_\kappa}{\psi_s}>0$, with $\psi_s$ positive in the cell of lowest energy.
The sign rule treats $\ell_\kappa$ and $\rho_\kappa$ in the same way and is therefore compatible with Eq.~(5).
The sign rule agrees with the continuation from $\kappa=0$ of Appendix~A as long as $\ipp{\ell_\kappa+\rho_\kappa}{\psi_s}$ does not vanish between $0$ and $\kappa$.
We obtain $\ell_1$ of Theorem~3 from the linear system $(\tilde L_0+r_s)\ell_1=A\psi_s$ with the condition $\ipp{\psi_s}{\ell_1}=0$.
We compute the time evolution with a Krylov method, which approximates the action of $\e^{t\tilde L}$ on a vector in a small space of vectors.
We build the space with the matrix $(I-\frac{1}{2}\tilde L)^{-1}$ and check the convergence.
At late times we take renormalized time steps with the component of the steady state removed.

\emph{Sweep over $\kappa$.}
For the landscape of Fig.~1 we computed the slowest mode at 65 values of $\kappa$ between $-18$ and $18$ on $320^2$ cells.
The spacing of the values is $0.25$ for $|\kappa|\le3$, $0.5$ for $3.5\le|\kappa|\le7.5$, and $1$ for $8\le|\kappa|\le18$.
Figure~2(a) uses the amplitudes of the sweep at $\kappa=\pm0.5$, $\pm2$, and $\pm6$.
For the pair of Fig.~1, we interpolated $M(\kappa)$ and $M(-\kappa)$ linearly between the values of the sweep.
The Mpemba effect occurs at neither direction for $|\kappa|<1.11$, only at $+|\kappa|$ for $1.11<|\kappa|<5.29$, at both directions for $5.29<|\kappa|<11.13$, and only at $-|\kappa|$ for $11.13<|\kappa|\le18$.
The sweep ends at $|\kappa|=18$.

\emph{Ensembles S and B.}
We built the two ensembles of Sec.~S4 as follows.
We drew random landscapes with the random seed 55, with three wells and four wells in turn, on $48^2$ cells.
We discarded a draw if the weights of the grid underflow or if the second rate at $\kappa=0$ is smaller than $1.3$ times the slowest rate.
For each kept draw we computed $a_0$ at 90 log-spaced temperatures between $1.01\,\Tb$ and $30\,\Tb$.
If $a_0$ changes sign on the 90 temperatures, the draw joins ensemble~S.
If $a_0$ does not change sign and more than $2\%$ of the pairs of the 90 temperatures show the Mpemba effect at $\kappa=0$, the draw joins ensemble~B.
We stopped when both ensembles had 24 landscapes, after 360 draws.
We recomputed the 48 landscapes on $96^2$ cells at $\kappa=0$ and at $\kappa=\pm0.05$, $\pm0.1$, $\pm0.2$, $\pm0.4$, $\pm0.8$, and $\pm1.6$.
All 48 landscapes have non-negative rates up to $|\kappa|=1.6$.
For a landscape of ensemble~B, we chose four cold temperatures of the 90 temperatures and solved $M_0(\beta_h)=0$ for one boundary point $\beta_h^0$ at each cold temperature.
The 24 landscapes give 96 boundary points.
At the six strengths, both shifted boundaries were found in 238 cases, which are the 238 widths of Fig.~\ref{figS-weak}(a).
Fewer boundaries are found at larger $|\kappa|$, because the two shifted boundaries meet near a point where the boundary reaches the diagonal $T_c=T_h$.
For the 18 widths on the landscape of Fig.~1, we used five cold temperatures between $1.465\,\Tb$ and $2.200\,\Tb$, on $320^2$ cells.
We used seven strengths between $|\kappa|=0.02$ and $|\kappa|=1.6$.
Both shifted boundaries were found in 18 cases, all with $|\kappa|\le0.4$.
Every median of Sec.~S4 is taken over the cases in which both strong-Mpemba points or both boundaries were found.
The code archive gives the search for the strong-Mpemba points and for the boundaries, the choice of the cold temperatures, and the stored result of every case.

\emph{Typicality test: recipe.}
Figure~2(b) and Table~\ref{tabS-typ} show the results of a test in four steps.
(1)~We drew random landscapes one after another with the random seed 55, with three wells for odd draw numbers and four wells for even draw numbers.
(2)~On $96^2$ cells we discarded a draw in four cases.
In the first case, the weights of the grid underflow.
In the second case, the second rate at $\kappa=0$ is smaller than $1.3$ times the slowest rate.
In the third case, a rate of the grid is negative at a strength $|\kappa|<2$.
In the fourth case, the slowest eigenvalue is complex at $|\kappa|=0.5$ or at $|\kappa|=2$.
(3)~We stopped after 48 accepted landscapes, which needed 54 draws.
(4)~For each accepted landscape we classified the 7140 pairs of 120 log-spaced temperatures between $1.005\,\Tb$ and $30\,\Tb$, at $|\kappa|=0.5$ and at $|\kappa|=2$, with the rule of Sec.~S1.
We selected nothing else.
On the same grid and with the same temperatures, $75.1\%$ of the pairs of the landscape of Fig.~1 show the Mpemba effect without circulation, and no strong-Mpemba temperature lies in the range of temperatures.

\emph{Typicality test: results.}
Of the 48 landscapes, 40 show the Mpemba effect at $\kappa=0$ for no pair, and $a_0$ has no zero in the range of temperatures.
The other 8 landscapes show the Mpemba effect at $\kappa=0$ for some pairs.
Table~\ref{tabS-typ} lists the size of the switching region of every landscape with a switching region.
All 8 landscapes with the effect at $\kappa=0$ have a switching region at $|\kappa|=0.5$, and 7 of the 8 have a switching region at $|\kappa|=2$.
Of the 40 landscapes without the effect at $\kappa=0$, only K4-44 has a switching region.
The size $18.5\%$ of Table~\ref{tabS-typ} differs from the size $18.6\%$ of Fig.~2(a), which uses $320^2$ cells and 220 temperatures.
For K4-44, the strength $|\kappa|=0.5$ is not a weak circulation.
For the 120 temperatures on $96^2$ cells, $|a(\kappa;T)-a(-\kappa;T)|/2$ is between $0.24$ and $0.75$ of the amplitude at $\kappa=0$, with the normalization of Appendix~A.
The landscape K4-24 shows no effect at $\kappa=0$.
On $96^2$ cells, 24 of the 7140 pairs of K4-24, all with $T_c\ge23.9\,\Tb$, have opposite outcomes at $|\kappa|=0.5$.
On $128^2$ cells 2 of the pairs remain, and on $160^2$ cells no pair remains.
The 24 pairs are an error of the discretization, and we do not count the 24 pairs.
We repeated the test on $160^2$ cells.
For none of the other 47 landscapes does the repetition change whether the landscape has a switching region at $|\kappa|=0.5$ or at $|\kappa|=2$, or whether the landscape shows the effect at $\kappa=0$.
The two medians of Table~\ref{tabS-typ} do not change.
K4-52 is one of the 6 discarded draws, and the only reason is a complex pair of slowest eigenvalues at $|\kappa|=2$.
With K4-52 included at $|\kappa|=0.5$, where the slowest eigenvalue of K4-52 is real, the median at $|\kappa|=0.5$ over the landscapes with the effect at $\kappa=0$ is $10.3\%$ in place of $15.0\%$.

\begin{table}[t]
\caption{Size of the switching region in the typicality test, in percent of the 7140 pairs of 120 temperatures, on grids of $96^2$ cells (Sec.~S7).
The first nine rows are the random landscapes with a switching region.
The second column says whether a landscape shows the Mpemba effect for some pairs at $\kappa=0$.
K3-21 has an empty switching region at $|\kappa|=2$ and is the open dot of Fig.~2(b).
The interquartile range is the range between the first and the third quartile.
For K4-24, 24 pairs at $|\kappa|=0.5$ are an error of the discretization and are not counted (Sec.~S7).
The last two rows give the number of random landscapes with a smaller switching region than the landscape of Fig.~1.}
\label{tabS-typ}
\begin{ruledtabular}
\begin{tabular}{lccc}
Landscape & Effect at $\kappa=0$ & $|\kappa|=0.5$ & $|\kappa|=2$\\
\hline
K3-1 & yes & $2.5$ & $5.2$\\
K3-11 & yes & $10.3$ & $25.7$\\
K3-13 & yes & $5.9$ & $9.2$\\
K4-14 & yes & $51.5$ & $73.4$\\
K3-21 & yes & $32.7$ & $0.0$\\
K3-39 & yes & $19.7$ & $20.5$\\
K4-46 & yes & $87.3$ & $71.4$\\
K3-47 & yes & $0.4$ & $1.9$\\
K4-44 & no & $83.4$ & $1.6$\\
39 other random landscapes & no & $0$ & $0$\\
\hline
Median of the 8 landscapes with the effect at $\kappa=0$ & & $15.0$ & $14.8$\\
Interquartile range of the 8 landscapes & & $5.0$ to $37.4$ & $4.3$ to $37.1$\\
Median of all 48 random landscapes & & $0$ & $0$\\
Interquartile range of all 48 random landscapes & & $0$ to $0$ & $0$ to $0$\\
Largest size of all 48 random landscapes & & $87.3$ & $73.4$\\
Number of the 48 random landscapes with a switching region & & $9$ & $8$\\
\hline
Landscape of Fig.~1 & yes & $18.5$ & $58.8$\\
Number of the 48 random landscapes with a smaller size & & $43$ & $46$\\
Number of the 8 landscapes with the effect at $\kappa=0$ and a smaller size & & $4$ & $6$\\
\end{tabular}
\end{ruledtabular}
\end{table}

\emph{Verification of the assumption on the slowest mode.}
The shift-and-invert Arnoldi method finds the eigenvalues closest to the shift.
With a circulation, an eigenvalue with a larger real part than $-r$ and a large imaginary part is farther from the shift than $-r$ and can be missed.
We therefore verified at every parameter value that $-r$ is the nonzero eigenvalue with the largest real part, by one of three methods.
Method~(i) uses the inequality of Ky Fan~\cite{Fan1950}.
By the inequality, the sum of the $k$ largest real parts of the eigenvalues of a matrix is at most the sum of the $k$ largest eigenvalues of the symmetric part of the matrix.
The symmetric part of $\tilde L(\kappa)$ is $\tilde L_0$, with the real eigenvalues $0>-r_s>-r_s'\ge\dots$.
The three largest real parts of the eigenvalues of $\tilde L(\kappa)$ therefore add up to at most $-r_s-r_s'$.
A third eigenvalue with a real part of at least $-r$, in addition to $0$ and $-r$, would make the sum at least $-2r$.
If $2r<r_s+r_s'$, a third eigenvalue with a real part of at least $-r$ does not exist.
We call $(r_s+r_s'-2r)/(r_s+r_s')$ the margin of method~(i).
Method~(ii) applies if $2r\ge r_s+r_s'$.
The Arnoldi method on the matrix $\e^{\tau\tilde L}$, with $\tau=1/r$ and with the component of the steady state removed, gives the eigenvalues with the largest real parts for every imaginary part.
Method~(iii) computes all eigenvalues and is used for the Fourier method and for the rings.
We call an eigenvalue $\lambda$ real if $|\mathrm{Im}\,\lambda|<10^{-7}\,|\mathrm{Re}\,\lambda|$.
For every slowest mode we stored the ratio $r_2/r$ of the second rate to the slowest rate and the overlap of the normalized left and right eigenvectors.
The inverse of the overlap is the condition number of the eigenvalue, which measures the sensitivity of the eigenvalue to a perturbation of the matrix.
Table~\ref{tabS-verif} lists the results for every set of data.
The grid has the same eigenvalues at $+\kappa$ and at $-\kappa$, so the verification at one direction is sufficient.

\begin{table}[t]
\caption{Verification of the assumption on the slowest mode (Sec.~S7).
Each row is one set of data.
The column ``Points'' gives the number of parameter values at which the slowest mode was verified.
The column ``Method'' gives the method, (i), (ii), or (iii), and the number of points for each method if two methods were used.
The columns ``$r_2/r$'' and ``Overlap'' give the smallest ratio of the second rate to the slowest rate and the smallest overlap of the left and right eigenvectors in the set.
A dash marks a value that was not stored for the set.
The margin of method~(i) is $(r_s+r_s'-2r)/(r_s+r_s')$.}
\label{tabS-verif}
\small
\begin{tabular}{>{\raggedright\arraybackslash}p{0.29\textwidth}@{\hspace{1.2em}}r@{\hspace{1.2em}}>{\raggedright\arraybackslash}p{0.12\textwidth}@{\hspace{1em}}c@{\hspace{1em}}c@{\hspace{1.2em}}>{\raggedright\arraybackslash}p{0.31\textwidth}}
\hline\hline
Set of data and grid & Points & Method & $r_2/r$ & Overlap & Remarks\\
\hline
Sweep over $\kappa$ on the landscape of Fig.~1, $320^2$ cells, repeated on $160^2$ cells for $|\kappa|\le9$ & 65 & (i) 35, (ii) 30 & $1.95$ & $0.988$ & Method (i) for $|\kappa|\le5.5$, with the margin $0.14$ at $\kappa=\pm3$. Method (ii) for $|\kappa|\ge6$, where every other nonzero eigenvalue has a real part of at most $-5.85\,r$. The smallest ratio $r_2/r$ occurs at $\kappa=0$.\\
Ensembles S and B, $96^2$ cells, $\kappa=0$ and six strengths at both directions & 620 & (i) 588, (ii) 32 & $1.28$ & $0.57$ & Two landscapes of ensemble~S have a complex pair of slowest eigenvalues at $|\kappa|=1.6$. The four points are left out.\\
Typicality test, landscape of Fig.~1 and 48 random landscapes, $96^2$ cells, $|\kappa|=0.5$ and $2$ & 196 & (i) 156, (ii) 40 & $1.26$ & $0.60$ & K4-52 at $|\kappa|=0.5$ on $96^2$ cells: method (i).\\
Typicality test, 48 random landscapes, $160^2$ cells, $|\kappa|=0.5$ and $2$ & 192 & (i) 152, (ii) 40 & $1.26$ & $0.60$ & K4-24 at $|\kappa|=0.5$ on $128^2$ cells: method (i).\\
Widths on the landscape of Fig.~1, $320^2$ cells, seven strengths from $|\kappa|=0.02$ to $1.6$ & 14 & (i) & -- & -- & Margin at least $0.23$.\\
K4-20, $96^2$ cells, $\kappa=0$, $\pm0.25$, and $\pm1$ & 5 & (i) & $2.19$ & $0.96$ & Margin at least $0.28$.\\
Fourier method, landscape of Fig.~1, $64^2$ modes, $\kappa=0$ and $\pm3$ & 3 & (iii) & $1.95$ & -- & $r_2/r\ge4.89$ at $\kappa=\pm3$. All eigenvalues with a real part above $-5r$ are real.\\
Random rings, 500 rings, nine circulations at both directions & 8996 & (iii) & $1.22$ & -- & At $|j|=0.9\,j_{\max}$, two rings have a complex pair of slowest eigenvalues and are left out.\\
\hline\hline
\end{tabular}
\end{table}

\emph{Convergence.}
Table~\ref{tabS-conv} lists the quantities of Fig.~1 on four grids and for the Fourier method.
The values of the Fourier method do not change between $64^2$ and $80^2$ modes at the digits shown.
An extrapolation of the values on $224^2$ and on $320^2$ cells, for an error proportional to $h^2$, gives $r=0.194197$ and the ratios $0.5029$ at $\kappa=+3$ and $1.2772$ at $\kappa=-3$.
The extrapolated values agree with the values of the Fourier method within $4\times10^{-7}$.
Every slowest eigenvalue is real.
At $\kappa=\pm3$, the ratio $r_2/r$ is between $4.89$ and $4.90$, and the overlap of the left and right eigenvectors is $0.988$.
The classification of all pairs of the landscape of Fig.~1 on $112^2$ cells and on $160^2$ cells gives the same class for $99.8\%$ of the pairs, and for at least $99.5\%$ of the pairs at each strength.

\begin{table}[t]
\caption{Convergence of the quantities of Fig.~1.
The first four columns of values are finite-volume values on grids of $112^2$ to $320^2$ cells, and the last column is the Fourier method on $64^2$ modes (Sec.~S7).
The rows are the slowest rate $r$ at $|\kappa|=3$, the ratio of the amplitudes of the hot start and the cold start at $\kappa=+3$ and at $\kappa=-3$, the time at which the two total-variation curves cross at $\kappa=+3$, and the slowest rate at $\kappa=0$.
Rates and times are in the units of Sec.~S1.
The crossing time was not computed with the Fourier method.}
\label{tabS-conv}
\begin{ruledtabular}
\begin{tabular}{lccccc}
Quantity & $112^2$ & $160^2$ & $224^2$ & $320^2$ & Fourier\\
\hline
$r$ at $|\kappa|=3$ & $0.194333$ & $0.194264$ & $0.194231$ & $0.194214$ & $0.194197$\\
$|a(\kappa;T_h)/a(\kappa;T_c)|$ at $\kappa=+3$ & $0.5001$ & $0.5015$ & $0.5022$ & $0.5025$ & $0.5029$\\
$|a(\kappa;T_h)/a(\kappa;T_c)|$ at $\kappa=-3$ & $1.2768$ & $1.2770$ & $1.2771$ & $1.2771$ & $1.2772$\\
Crossing time at $\kappa=+3$ & $2.6844$ & $2.6851$ & $2.6854$ & $2.6855$ & --\\
$r$ at $\kappa=0$ & $0.152972$ & $0.152917$ & $0.152891$ & $0.152878$ & $0.152864$\\
\end{tabular}
\end{ruledtabular}
\end{table}

\emph{Code.}
The code and the stored results will be made openly available on Zenodo upon journal publication.
The file \texttt{README.md} of the archive lists the script that produces each figure and each table.

\emph{AI assistance.}
Anthropic's Claude Opus 5.5 assisted with language refinement, with scripts, and with some of the proofs; the authors checked every proof and validated every script.

\FloatBarrier
\section{S8.\texorpdfstring{\quad}{ }The inverse effect}\label{sec:inverse}

In the inverse Mpemba effect, both starts are colder than the bath, $T_{\rm far}<T_{\rm near}<\Tb$, and the start at $T_{\rm far}$ ends closer to $\pi$ than the start at $T_{\rm near}$~\cite{LuRaz2017,Kumar2022}.
The theorems of this Supplemental Material hold for $\beta<0$, which is the case of a start colder than the bath.
At $t=0$ the start at $T_{\rm far}$ is at least as far from $\pi$ as the start at $T_{\rm near}$ in every monotone distance, and strictly farther in the total-variation distance (Sec.~S1).
If the magnitudes of the two amplitudes differ, the start at $T_{\rm far}$ ends closer to $\pi$ exactly when $|a(\kappa;T_{\rm far})|<|a(\kappa;T_{\rm near})|$.
We computed one example, the landscape K4-20 with four wells, which we selected by a rule.
K4-20 is the first draw of a sequence of random landscapes that passes a screen on $40^2$ cells.
The sequence has the random seed 88 and three wells and four wells in turn, and K4-20 is draw 20.
The screen has two conditions at $\kappa=0$.
First, the second rate is at least twice the slowest rate.
Second, the inverse effect occurs in more than $5\%$ of the pairs of 70 log-spaced temperatures between $0.3\,\Tb$ and $0.99\,\Tb$.
The screen requires the inverse effect without circulation, so K4-20 is not a typical landscape.
We classified the pairs of 120 log-spaced temperatures between $0.3\,\Tb$ and $0.99\,\Tb$ on $96^2$ cells.
Of the pairs, $21\%$ have opposite outcomes at $|\kappa|=0.25$, and $49\%$ at $|\kappa|=1$.
The two percentages are not typical values.

\FloatBarrier
\bibliography{refs}